\documentclass[10pt,twocolumn,letterpaper]{article}
\PassOptionsToPackage{table}{xcolor}
\usepackage[pagenumbers]{cvpr}

\usepackage{amsmath,amssymb}
\usepackage{booktabs,tabularx,multirow,colortbl,makecell,pifont,textcomp}
\usepackage{placeins}
\definecolor{illgray}{RGB}{140,140,140}
\newcommand{\method}{\textbf{\texttt{OmniMAC}}}
\newcommand{\methodintro}{\textbf{\texttt{OmniMAC}}}%
\usepackage[most]{tcolorbox}
\newcommand{\chg}[1]{#1}%
\usepackage[normalem]{ulem}
\usepackage{afterpage}%
\newcommand{\avgnew}[1]{#1}%

\newcommand{\tabfontmain}{\fontsize{8}{8.2}\selectfont\renewcommand{\arraystretch}{1}\setlength{\tabcolsep}{3pt}}%
\newcommand{\tabfont}{\fontsize{8.5}{9}\selectfont\renewcommand{\arraystretch}{1}\setlength{\tabcolsep}{3pt}}%
\newcommand{\tabgroup}[1]{\textbf{#1}}
\newcommand{\tabnote}{\fontsize{7}{8}\selectfont}

\usepackage{algorithm}
\usepackage{algpseudocode}
\newtcolorbox{promptbox}[1]{enhanced, breakable=false, colback=gray!5, colframe=blue!70!black,
  coltitle=white, fonttitle=\bfseries\small, title={#1}, arc=1.5mm, boxrule=0.6pt,
  left=1.5mm, right=1.5mm, top=1mm, bottom=1mm, fontupper=\footnotesize}
\newcommand{\promptrole}[1]{\textbf{\textit{[#1]}}\ }
\definecolor{cvprblue}{rgb}{0.21,0.49,0.74}
\usepackage[pagebackref,breaklinks,colorlinks,allcolors=cvprblue]{hyperref}

\newcommand{\vsrev}[1]{#1}
\newcommand{\revn}{}
\newcommand{\tlred}[1]{#1}

\def\confName{}
\def\confYear{}

\title{\makebox[0pt][r]{\smash{\raisebox{-22.1pt}{\includegraphics[height=34pt]{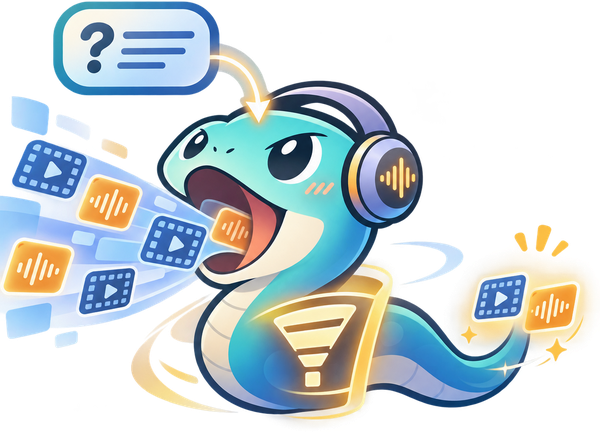}}}\hspace{9pt}}Extreme Omnimodal Video Token Reduction\\via State-Space Scanning}
\author{
Kyeongyoon Lee$^{1}$\quad Soyun Choi$^{1}$\quad Jaehyuk Yeon$^{2}$\quad Aecheon Jung$^{1}$\\
Josep Marques$^{3}$\quad Youngeun Kim$^{2}$\quad Sungeun Hong$^{3}$\\[3pt]
$^{1}$Department of Immersive Media Engineering, Sungkyunkwan University\\
$^{2}$School of Electrical Engineering, Korea University\\
$^{3}$Department of Applied Artificial Intelligence, Sungkyunkwan University\\[5pt]
{\small \href{https://aim-skku.github.io/OmniMAC}{\textcolor[HTML]{1978C8}{\texttt{https://aim-skku.github.io/OmniMAC}}}}\vspace*{-16pt}
}



\begin{document}
\raggedbottom
\setlength{\dbltextfloatsep}{18pt plus 2pt minus 2pt}
\maketitle
\begin{abstract}
Omni-modal large language models reason over video and audio, but they can afford only a few percent of a long video's audio--visual tokens.
Yet the sounds and scenes that answer a question can lie far apart in time.
Most existing methods relate audio and video only within local windows and miss such distant evidence.
Methods that attend over the whole stream avoid this, but their cost grows quadratically with its length.
We propose \method, a compression module that reads the interleaved audio--visual stream with a question-conditioned selective state-space scan at linear cost.
Its recurrent state, however, favors recent inputs, so early evidence tends to be overlooked.
Our key finding is that scoring tokens by their relevance to the question regardless of position recovers distant evidence.
This position-independent relevance links audio to video more strongly than LLM attention.
\method\ scores tokens using selective-scan parameters and splits the budget across time and modalities.
\avgnew{With 5\% of tokens, \method\ outperforms the compared methods overall on six benchmarks} and even matches full-token accuracy on LVOmniBench.
On OmniVideoBench, it also cuts prefill compute by 26.6$\times$ and latency by 2.4$\times$ compared with full tokens.
\end{abstract}

\section{Introduction}
\label{sec:intro}

Omni-modal large language models~\cite{omni2025qwen,qwen3omni2025,minicpmo452026} answer questions about videos lasting minutes to hours~\cite{videomme2025,lvomnibench2026}.
Such videos yield tens of thousands of audio--visual tokens, far more than the language model can afford.
A practical solution is to keep only a few percent of them before the language model~\cite{echoingpixels2025}.
However, the sounds and scenes that answer a question can lie far apart in time~\cite{lvomnibench2026}.

\begin{figure}[t]
  \centering
  \captionsetup[subfigure]{skip=0pt}

  \includegraphics[width=\linewidth]{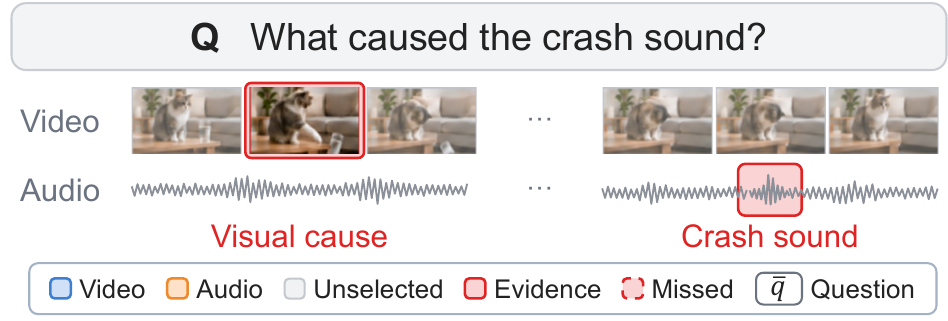}
  \par\vspace{-2pt}

  \begin{subfigure}{\linewidth}
    \centering
    \includegraphics[width=\linewidth]{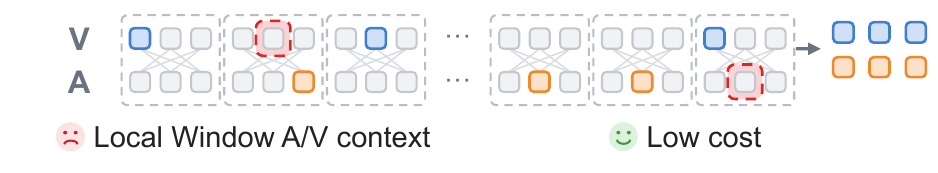}
    \caption{Local-window}
    \label{fig:teaser-local}
  \end{subfigure}\par\vspace{7pt}

  \begin{subfigure}{\linewidth}
    \centering
    \includegraphics[width=\linewidth]{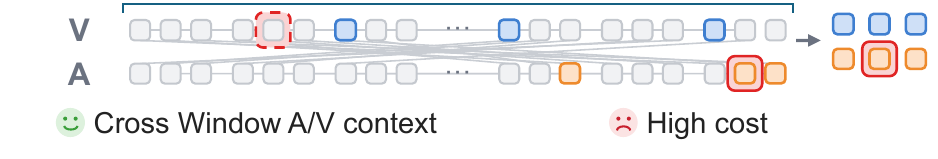}
    \caption{Global Attention}
    \label{fig:teaser-global}
  \end{subfigure}\par\vspace{7pt}

  \begin{subfigure}{\linewidth}
    \centering
    \includegraphics[width=\linewidth]{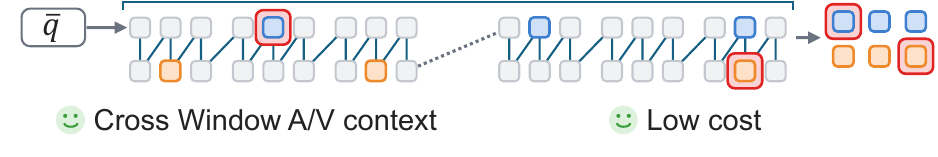}
    \caption{\method\ (ours)}
    \label{fig:teaser-ours}
  \end{subfigure}

    \caption{Comparison of omnimodal token compression methods.
    (a) Local-window selection can miss related evidence across chunks.
    (b) Global attention links distant evidence at quadratic cost.
    (c) \method\ uses a question-conditioned selective scan and decay-free relevance to preserve distant evidence at linear cost.}
  \label{fig:teaser}
\end{figure}%

\begin{figure*}[t]
  \centering
  \captionsetup[subfigure]{justification=centering,singlelinecheck=false,skip=1pt}

  \begin{subfigure}[t]{0.227\textwidth}
    \centering\vspace{0pt}
    \includegraphics[width=\linewidth]{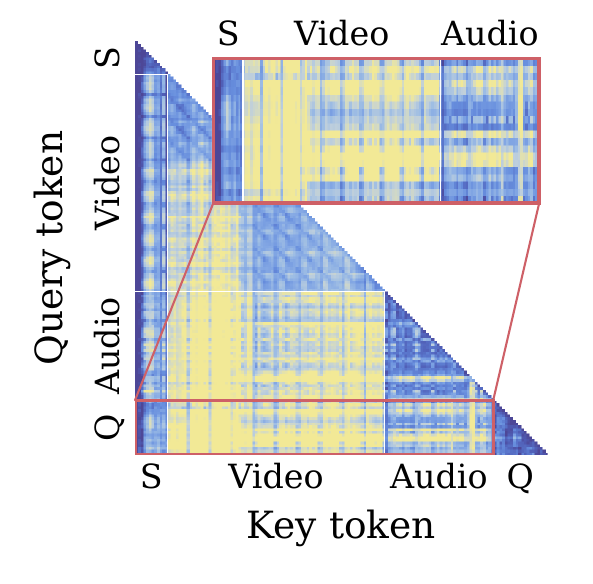}
    \captionsetup{margin={0.152\linewidth,0pt}}
    \caption{LLM Attention}
    \label{fig:motivation-a}
  \end{subfigure}%
  \begin{subfigure}[t]{0.190\textwidth}
    \centering\vspace{0pt}
    \includegraphics[width=\linewidth]{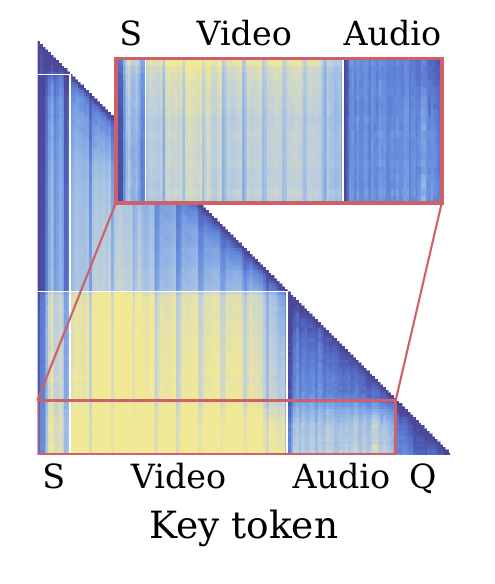}
    \captionsetup{margin={0pt,0.015\linewidth}}
    \caption{Decayed Implicit\protect\\Attention}
    \label{fig:motivation-b}
  \end{subfigure}%
  \begin{subfigure}[t]{0.276\textwidth}
    \centering\vspace{0pt}
    \includegraphics[width=\linewidth]{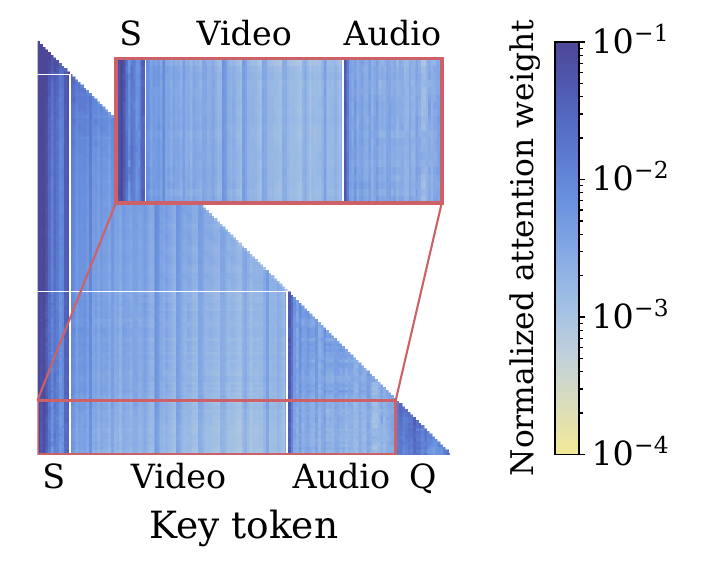}
    \captionsetup{margin={0pt,0.323\linewidth}}
    \caption{Decay-Free Implicit\protect\\Attention}
    \label{fig:motivation-c}
  \end{subfigure}%
  \begin{subfigure}[t]{0.28\textwidth}
    \centering\vspace{0pt}
    \includegraphics[width=\linewidth]{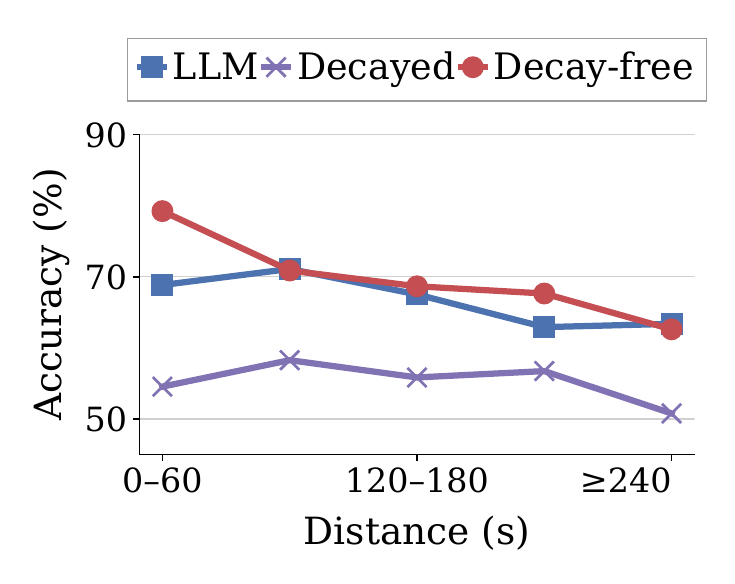}
    \captionsetup{margin={0.123\linewidth,0pt}}
    \caption{Distant-evidence QA}
    \label{fig:motivation-d}
  \end{subfigure}

  \caption{Removing the distance decay of the selective scan recovers distant evidence. (a) Language-model attention and the scan's implicit attention (b) with and (c) without the decay, from the question (close-ups) to audio--visual tokens. The decay suppresses tokens far from the question; without it, the question reaches distant video as well as audio. (d) QA accuracy with the tokens selected by each map's score, grouped by the time between evidence and question. Decay-free scoring is the most accurate overall and beats decayed scoring at every distance. Setup details are in the supplementary material.}
  \label{fig:motivation}
\end{figure*}%

Existing omni-modal token compression methods are either training-free or training-based.
Most training-free methods that compress tokens before the language model rely on audio cues~\cite{omnizip2025,dash2026}, question relevance~\cite{omniselect2026}, or cross-modal redundancy~\cite{remo2026}.
These methods are mainly evaluated at roughly 25--50\% retention.
At a retention of only a few percent, however, preserving information becomes harder without learning to consolidate it~\cite{zhang2025xcomp}.
Alternatively, pruning inside the language model~\cite{omnipack2026,seats2026,omnidrop2026} compresses more aggressively but still passes many tokens through the early layers.
Training-based methods learn to keep task-relevant information in fewer tokens and outperform several training-free baselines at matched retention~\cite{echoingpixels2025,omnisift2026}.
However, they either restrict audio--visual interactions to short chunks~\cite{omnisift2026,avoc2026} or use global attention with quadratic cost~\cite{echoingpixels2025}, as shown in \Cref{fig:teaser}.
In practice, the global-attention compressor dominates the runtime.
With the 3B model on DailyOmni at 5\% retention, the compression module of EchoingPixels takes 136.2 of its 174.8\,ms forward pass, about 78\%~\cite{echoingpixels2025}.
This leaves an open question: \emph{how can long videos be compressed efficiently without losing audio--visual evidence that lies far apart?}

In this study, we propose \methodintro\ (\textbf{Omni}modal \textbf{M}amba-based \textbf{A}udio-visual \textbf{C}ompression), a learned framework that reduces audio--visual tokens before they reach the language model.
It builds on selective state-space models such as Mamba~\cite{gu2023mamba,dao2024mamba2}, whose recurrent state carries context across long sequences in linear time.
Prior work has used this property for video-only token compression~\cite{islam2025bimba,mambamia2025}.
Omni-modal questions, however, often combine what is heard with what is seen~\cite{omnivideobench2025}, even when the two lie far apart~\cite{lvomnibench2026}.
Compressing each stream independently can break these links.
\method\ therefore scans temporally interleaved audio and video with one shared recurrent state, carrying information across modalities and segments.
The question conditions both the scan and token scoring, guiding how context is formed and which tokens are kept.

Even with whole-stream context, however, selection can still be biased by position~\cite{endo2025feather,jiang2026stateful}.
If relevance is read from the scan's implicit attention~\cite{ali2024hidden}, its distance-dependent decay weakens evidence far from the question (\Cref{fig:motivation-b}).
Removing this decay lets relevance reflect the question without directly penalizing distance.
The question then attends to video as well as the audio right before it (\Cref{fig:motivation-a,fig:motivation-b,fig:motivation-c}).
The maps also suggest stronger audio--visual alignment, and decay-free scores select distant evidence more accurately (\Cref{fig:motivation-d}).
Unlike quadratic global attention, this relevance comes directly from the linear-time scan.
Based on these observations, we use decay-free relevance to select tokens and guide segment and modality budgets.
Local temporal modeling and anchor merging further preserve local detail and unselected context.

\begin{figure*}[t]
  \centering
  \includegraphics[width=0.99\textwidth]{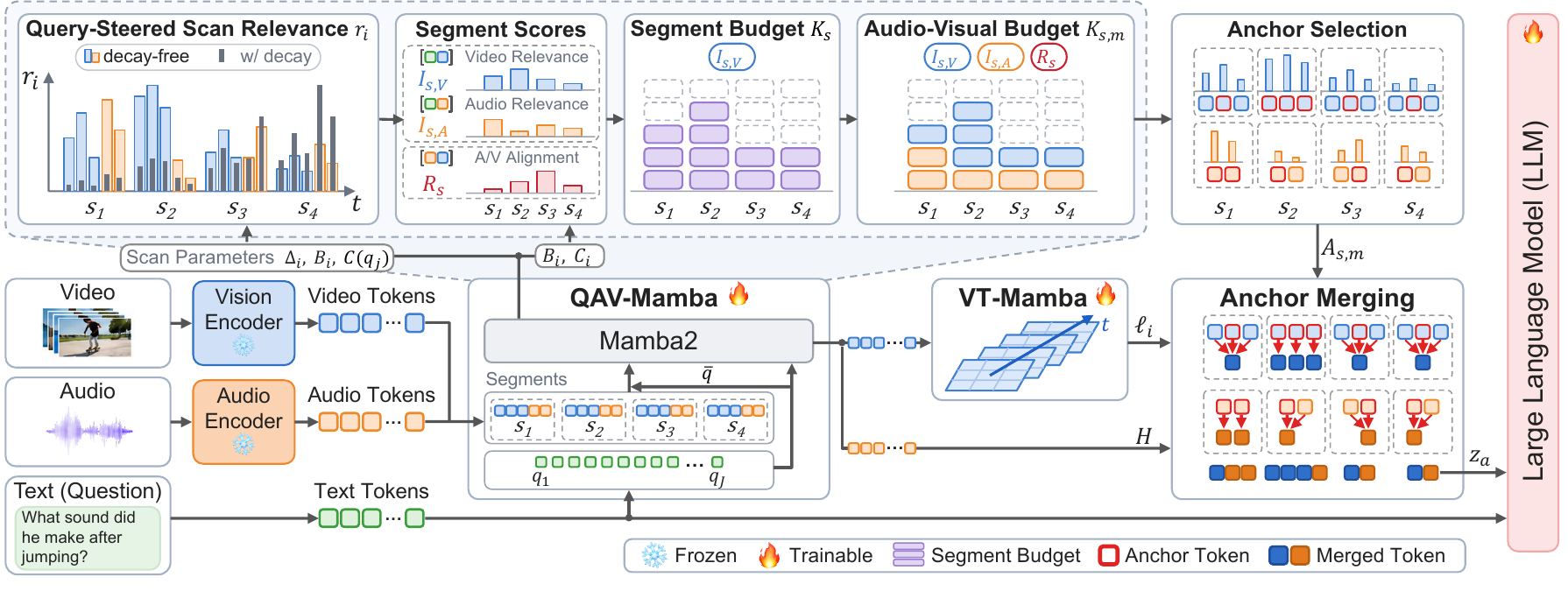}
\caption{\method\ overview. (i) QAV-Mamba scans the interleaved stream for Query-Steered Scan Relevance $r_i$, the question's implicit attention without the distance decay of \cref{eq:hidden} (colored bars); with decay (gray bars), distant evidence would score low. (ii) $r_i$ gives video and audio query relevance $I_{s,V}$, $I_{s,A}$, and $R_s$ measures audio--video alignment. Segment budgets $K_s$ follow $I_{s,V}$ at inference, and each segment splits it across modalities by $I_{s,V}$, $I_{s,A}$ and $R_s$. Top-scoring tokens (red box) become $K$ anchors. (iii) VT-Mamba adds local temporal context to video; audio retains shared-scan features. (iv) Non-anchor tokens merge into their most similar anchor per modality.}
  \label{fig:overview}
\end{figure*}%

Our contributions are as follows:
\begin{itemize}
    \item
    We introduce \method, a pre-LLM framework that efficiently links audio and video across the whole stream with one shared, question-conditioned selective scan.

    \item
    We show that decay-free relevance recovers distant evidence, and use it to select tokens and split the budget across time and modalities.

    \item
    At 5\% audio--visual token retention, \method\ \avgnew{outperforms the compared compression methods overall on six benchmarks} and even matches full-token accuracy on LVOmniBench.
    On OmniVideoBench, it reduces decoder prefill FLOPs by 26.6$\times$ and latency by 2.4$\times$ while keeping 96\% of full-token accuracy.
\end{itemize}

\section{Related Work}
\label{sec:related}
\subsection{Omni-Modal Token Compression}
Building on advances in visual token compression~\cite{fastv2024,visionzip2024,holitom2025}, recent work extends token reduction to omni-modal inputs.
Training-free approaches use audio cues or question relevance to reduce tokens before the language model.
OmniZip~\cite{omnizip2025} uses audio cues to guide video compression.
Audio-driven temporal segmentation further adapts compression to changing content~\cite{dash2026}.
Query-guided methods allocate modality budgets according to question relevance~\cite{omniselect2026}.
OmniPack~\cite{omnipack2026} combines pre-LLM compression with pruning inside the language model.
Tokens removed at later layers still incur computation in earlier layers.
Training-based designs learn chunk-level token selection~\cite{omnisift2026} or query-driven retrieval of relevant audio--visual content~\cite{avoc2026}.
Although chunk-based processing captures local audio--visual relationships, it limits interactions across distant segments.
Global attention can model these interactions but incurs quadratic cost over the full stream~\cite{echoingpixels2025}.
\method\ instead builds joint audio--visual context across segments with a shared recurrent state in linear time.
It reads question relevance from the implicit attention of the scan~\cite{ali2024hidden} without positional bias, so distant evidence still guides segment budgets and token selection.

\subsection{Efficient Multimodal State-Space Models}
Selective state-space models provide input-dependent recurrence in linear time~\cite{gu2023mamba,dao2024mamba2}.
Unrolling this recurrence yields an implicit-attention interpretation~\cite{ali2024hidden}.
They also model audio~\cite{aum2024,ssamba2024} and multimodal grounding, fusion and segmentation~\cite{tmmamba2024,coupledmamba2024,avsmamba2025}.
OmniMamba~\cite{zou2026omnimamba} further unifies image--text understanding and generation.
These studies establish state-space models as efficient tools for temporal and cross-modal representation learning.
Mamba has also been applied to token compression.
BIMBA~\cite{islam2025bimba} and MambaMia~\cite{mambamia2025} compress video spatio-temporally.
Related approaches enrich visual features with temporal context before reduction~\cite{storm2025,stac2026}.
Others derive token importance from state-space parameters or scan outputs to prune visual tokens within the backbone~\cite{vimprune2024,dtp2026}.
However, these methods primarily focus on visual compression rather than preserving dependencies across distant audio--visual segments.
The question conditions both the shared recurrent updates and evidence ranking, guiding how cross-modal context is formed and which tokens are retained.
Moreover, we score relevance regardless of distance from the question and use it to allocate budgets across temporal segments and modalities and to select tokens throughout the stream.

\section{Method}
\label{sec:method}

Our proposed method scans the stream with the Query-conditioned Audio-Visual Mamba (QAV-Mamba), adds local temporal context to video with the Visual Temporal Mamba (VT-Mamba), and merges unselected tokens into anchors as shown in \Cref{fig:overview}.

\subsection{Preliminaries}
\label{sec:prelim}
\paragraph{Problem definition.}
We compress a long video's audio--visual tokens while preserving the evidence needed to answer a question.
The frozen encoders yield $N_V$ video and $N_A$ audio tokens ($N=N_V+N_A$). Given the final user-turn tokens $q_1,\dots,q_J$ (question, options and instruction), \method\ returns $K=\mathrm{round}(RN)$ tokens for the LLM at retention $R$.
Each two-second segment $s=1,\dots,S$ contains {$N_s=N_{s,V}+N_{s,A}$ tokens}, with $N_{s,m}$ tokens in modality group $(s,m)$, $m\in\{V,A\}$.

We use Mamba-2~\cite{dao2024mamba2} with $G$ head groups. Each head maps inputs $x_t$ to outputs $y_t$ through a state $h_t$:
\begin{equation}
  h_t = e^{\Delta_{t} A}\, h_{t-1} + \Delta_{t}\, x_t B_t^{\top}, \qquad y_t = h_t C_t + D x_t ,
  \label{eq:ssm}
\end{equation}
where $A<0$ is a decay rate, $D$ a skip weight, and the step $\Delta_t$, write direction $B_t$ and read direction $C_t$ depend on the input.
Unrolling \cref{eq:ssm} gives the implicit attention $\alpha_{t,i}$~\cite{ali2024hidden}
\begin{equation}
  \begin{aligned}
    \alpha_{t,i} &= \underbrace{C_t^{\top} B_i}_{\text{read--write}}\;\underbrace{e^{A\sum_{k=i+1}^{t}\Delta_k}}_{\text{decay}}\;\underbrace{\Delta_i}_{\text{step}},\\
    y_t &= \textstyle\sum_{i\le t}\alpha_{t,i}\,x_i+D\,x_t .
  \end{aligned}
  \label{eq:hidden}
\end{equation}
The read--write factor measures how much $t$ reads from what $i$ wrote, and the step how strongly $i$ writes.
The decay factor measures how much information written by token $i$ remains in the state at token $t$ and decreases as more tokens separate the two positions. %
This factor favors recent tokens, so we remove it only when scoring relevance (\Cref{sec:relevance}).

\subsection{Query-Conditioned Audio-Visual Mamba}
\label{sec:scan}
QAV-Mamba scans one interleaved sequence $[V_1,A_1,\dots,V_S,A_S]$, where $V_s$ holds the video tokens of segment $s$ frame by frame and $A_s$ its audio tokens in time order.
Scanning the video and then the audio of each segment in one state lets the model learn how the audio relates to the video of the same time span, and carries both into later segments.
We condition the scan on the question by concatenating the normalized embedding $u_i$ of token $i$ with $\bar q$, the mean of the normalized LLM input embeddings of the question.
\chg{The scan parameters are:}

\begin{equation}
  \begin{aligned}
    B_i &= W_B[u_i;\bar q], \qquad C_i = W_C[u_i;\bar q],\\
    \Delta_i &= \mathrm{softplus}\big(W_\Delta[u_i;\bar q]\big).
  \end{aligned}
  \label{eq:qcond}
\end{equation}
The question tokens pass through the same $W_C[\cdot\,;\bar q]$ as a separate sequence and give the read directions $C(q_j)$.
\avgnew{The recurrent outputs $y_i$ carry this question-aware context across segments and form the features $H$ for merging (\Cref{sec:merge}), while the scan parameters $B_i$, $C_i$ and $\Delta_i$ give relevance scores for budgets and anchors (\Cref{sec:relevance,sec:budget}).}

\subsection{Query-Steered Scan Relevance}
\begin{table*}[t]
\centering
\tabfontmain\setlength{\tabcolsep}{2.1pt}
\definecolor{apacktablegroup}{HTML}{F1F3F5}\definecolor{apackfull}{HTML}{EFEAE7}\definecolor{apackours}{HTML}{E9F2FF}
\caption{Accuracy (\%) across multiple benchmarks using Qwen2.5-Omni-3B.}
\label{tab:main-3b}
\setlength{\tabcolsep}{7.483pt}\begin{tabular}{@{}lc*{8}{c}@{}}%
\toprule
\multirow{2}{*}{Method} & \multirow{2}{*}{$R$ (\%)} & \multirow{2}{*}{WorldSense$\uparrow$} & \multirow{2}{*}{OmniVideoBench$\uparrow$} & \multirow{2}{*}{DailyOmni$\uparrow$} & \multirow{2}{*}{AVUT$\uparrow$} & \multirow{2}{*}{Video-MME$^{v}\uparrow$} & \multicolumn{3}{@{}c@{}}{\vsrev{video-SALMONN~2$^{s}\downarrow$}} \\
\cmidrule(l){8-10}
 & & & & & & & \vsrev{Miss} & \vsrev{Hal} & \vsrev{Total} \\
\midrule
\multicolumn{1}{@{}>{\columncolor{apackfull}[0pt][\tabcolsep]}l}{Full tokens} & \multicolumn{1}{>{\columncolor{apackfull}}c}{100} & \multicolumn{1}{>{\columncolor{apackfull}}c}{48.36} & \multicolumn{1}{>{\columncolor{apackfull}}c}{34.30} & \multicolumn{1}{>{\columncolor{apackfull}}c}{64.30} & \multicolumn{1}{>{\columncolor{apackfull}}c}{63.55} & \multicolumn{1}{>{\columncolor{apackfull}}c}{61.11} & \multicolumn{1}{>{\columncolor{apackfull}}c}{\vsrev{28.70}} & \multicolumn{1}{>{\columncolor{apackfull}}c}{\vsrev{9.57}} & \multicolumn{1}{>{\columncolor{apackfull}[\tabcolsep][0pt]}c@{}}{\vsrev{38.27}} \\
\multicolumn{10}{@{}>{\columncolor{apacktablegroup}[0pt][0pt]}l@{}}{\tabgroup{Retention $R=5\%$}} \\
Random & 5 & 37.70 & 30.40 & 44.31 & 43.83 & 54.22 & \vsrev{61.16} & \vsrev{9.40} & \vsrev{\underline{70.56}} \\
OmniZip~\cite{omnizip2025} & 5 & 36.13 & \underline{30.80} & 43.48 & 39.91 & 51.56 & \vsrev{71.11} & \vsrev{7.44} & \vsrev{78.54} \\
OmniSelect~\cite{omniselect2026} & 5 & 35.84 & 30.60 & 41.89 & 35.87 & 46.44 & \vsrev{88.14} & \vsrev{2.93} & \vsrev{91.08} \\
OmniPack~\cite{omnipack2026} & 5 & 39.50 & 30.60 & 45.23 & \underline{47.58} & OOM & \vsrev{66.52} & \vsrev{9.09} & \vsrev{75.61} \\
EchoingPixels~\cite{echoingpixels2025}$^{e}$ & 5 & \underline{40.90} & -- & \underline{52.88} & -- & \underline{55.70} & \vsrev{--} & \vsrev{--} & \vsrev{--} \\
\multicolumn{1}{@{}>{\columncolor{apackours}[0pt][\tabcolsep]}l}{\method} & \multicolumn{1}{>{\columncolor{apackours}}c}{5} & \multicolumn{1}{>{\columncolor{apackours}}c}{\textbf{43.16}} & \multicolumn{1}{>{\columncolor{apackours}}c}{\textbf{33.10}} & \multicolumn{1}{>{\columncolor{apackours}}c}{\textbf{55.77}} & \multicolumn{1}{>{\columncolor{apackours}}c}{\textbf{48.85}} & \multicolumn{1}{>{\columncolor{apackours}}c}{\textbf{57.44}} & \multicolumn{1}{>{\columncolor{apackours}}c}{\vsrev{36.60}} & \multicolumn{1}{>{\columncolor{apackours}}c}{\vsrev{10.15}} & \multicolumn{1}{>{\columncolor{apackours}[\tabcolsep][0pt]}c@{}}{\vsrev{\textbf{46.74}}} \\
\multicolumn{10}{@{}>{\columncolor{apacktablegroup}[0pt][0pt]}l@{}}{\tabgroup{Retention $R=10\%$}} \\
Random & 10 & 39.22 & 31.10 & 47.32 & 47.23 & 57.41 & \vsrev{50.76} & \vsrev{10.17} & \vsrev{\underline{60.93}} \\
OmniZip~\cite{omnizip2025} & 10 & 38.81 & 30.60 & 47.58 & 44.23 & -- & \vsrev{59.14} & \vsrev{8.84} & \vsrev{67.97} \\
OmniSelect~\cite{omniselect2026} & 10 & 37.99 & 30.50 & 45.07 & 40.48 & 50.52 & \vsrev{69.50} & \vsrev{5.80} & \vsrev{75.30} \\
OmniPack~\cite{omnipack2026} & 10 & 42.28 & \underline{32.00} & 50.50 & \underline{51.44} & OOM & \vsrev{57.05} & \vsrev{9.87} & \vsrev{66.91} \\
EchoingPixels~\cite{echoingpixels2025}$^{e}$ & 10 & \underline{43.50} & -- & \textbf{57.56} & -- & \underline{58.40} & \vsrev{--} & \vsrev{--} & \vsrev{--} \\
\multicolumn{1}{@{}>{\columncolor{apackours}[0pt][\tabcolsep]}l}{\method} & \multicolumn{1}{>{\columncolor{apackours}}c}{10} & \multicolumn{1}{>{\columncolor{apackours}}c}{\textbf{44.51}} & \multicolumn{1}{>{\columncolor{apackours}}c}{\textbf{33.60}} & \multicolumn{1}{>{\columncolor{apackours}}c}{\underline{57.44}} & \multicolumn{1}{>{\columncolor{apackours}}c}{\textbf{52.54}} & \multicolumn{1}{>{\columncolor{apackours}}c}{\textbf{59.11}} & \multicolumn{1}{>{\columncolor{apackours}}c}{\vsrev{32.50}} & \multicolumn{1}{>{\columncolor{apackours}}c}{\vsrev{8.96}} & \multicolumn{1}{>{\columncolor{apackours}[\tabcolsep][0pt]}c@{}}{\vsrev{\textbf{41.46}}} \\
\multicolumn{10}{@{}>{\columncolor{apacktablegroup}[0pt][0pt]}l@{}}{\tabgroup{Retention $R=25\%$}} \\
Random & 25 & 42.40 & 32.10 & 53.01 & 53.23 & \underline{59.89} & \vsrev{40.01} & \vsrev{10.41} & \vsrev{50.42} \\
OmniZip~\cite{omnizip2025} & 25 & 43.06 & 31.90 & 54.52 & 52.54 & \chg{58.19} & \vsrev{42.40} & \vsrev{10.17} & \vsrev{52.57} \\
OmniSelect~\cite{omniselect2026} & 25 & 42.94 & 33.00 & 55.43 & 52.88 & 58.56 & \vsrev{40.82} & \vsrev{9.06} & \vsrev{\underline{49.88}} \\
OmniPack~\cite{omnipack2026} & 25 & \underline{45.08} & \underline{33.40} & \underline{57.19} & \textbf{57.90} & OOM & \vsrev{45.73} & \vsrev{10.44} & \vsrev{56.17} \\
\multicolumn{1}{@{}>{\columncolor{apackours}[0pt][\tabcolsep]}l}{\method} & \multicolumn{1}{>{\columncolor{apackours}}c}{25} & \multicolumn{1}{>{\columncolor{apackours}}c}{\textbf{45.46}} & \multicolumn{1}{>{\columncolor{apackours}}c}{\textbf{34.90}} & \multicolumn{1}{>{\columncolor{apackours}}c}{\textbf{61.20}} & \multicolumn{1}{>{\columncolor{apackours}}c}{\underline{56.81}} & \multicolumn{1}{>{\columncolor{apackours}}c}{\textbf{60.81}} & \multicolumn{1}{>{\columncolor{apackours}}c}{\vsrev{28.23}} & \multicolumn{1}{>{\columncolor{apackours}}c}{\vsrev{7.10}} & \multicolumn{1}{>{\columncolor{apackours}[\tabcolsep][0pt]}c@{}}{\vsrev{\textbf{35.32}}} \\
\bottomrule
\end{tabular}
\par\vspace{0.5pt}{\tabnote\raggedright$^{e}$\vsrev{From its paper}~\cite{echoingpixels2025}. $^{v}$\vsrev{With audio, no subtitles.} \vsrev{$^{s}$Caption error rate (\%), GPT-4o-mini judge.} \vsrev{OOM: out of memory.} Bold/underline: best/second-best compression method.\par}
\end{table*}
\begin{table*}[t]
\centering
\tabfontmain\setlength{\tabcolsep}{2.1pt}
\definecolor{apacktablegroup}{HTML}{F1F3F5}\definecolor{apackfull}{HTML}{EFEAE7}\definecolor{apackours}{HTML}{E9F2FF}
\caption{Accuracy (\%) across multiple benchmarks using Qwen2.5-Omni-7B.}
\label{tab:main-7b}\label{tab:main-benchmarks}
\setlength{\tabcolsep}{11.926pt}\begin{tabular}{@{}lc*{7}{c}@{}}%
\toprule
\multirow{2}{*}{Method} & \multirow{2}{*}{$R$ (\%)} & \multirow{2}{*}{WorldSense$\uparrow$} & \multirow{2}{*}{OmniVideoBench$\uparrow$} & \multirow{2}{*}{DailyOmni$\uparrow$} & \multirow{2}{*}{AVUT$\uparrow$} & \multicolumn{3}{@{}c@{}}{\vsrev{video-SALMONN~2$^{s}\downarrow$}} \\
\cmidrule(l){7-9}
 & & & & & & \vsrev{Miss} & \vsrev{Hal} & \vsrev{Total} \\
\midrule
\multicolumn{1}{@{}>{\columncolor{apackfull}[0pt][\tabcolsep]}l}{Full tokens} & \multicolumn{1}{>{\columncolor{apackfull}}c}{100} & \multicolumn{1}{>{\columncolor{apackfull}}c}{49.87} & \multicolumn{1}{>{\columncolor{apackfull}}c}{37.20} & \multicolumn{1}{>{\columncolor{apackfull}}c}{66.30} & \multicolumn{1}{>{\columncolor{apackfull}}c}{66.32} & \multicolumn{1}{>{\columncolor{apackfull}}c}{\vsrev{24.69}} & \multicolumn{1}{>{\columncolor{apackfull}}c}{\vsrev{9.14}} & \multicolumn{1}{>{\columncolor{apackfull}[\tabcolsep][0pt]}c@{}}{\vsrev{33.82}} \\
\multicolumn{9}{@{}>{\columncolor{apacktablegroup}[0pt][0pt]}l@{}}{\tabgroup{Fine-tuned LLM + training-free compression}} \\
Random & 5 & 38.18 & 29.60 & 46.40 & 45.27 & \vsrev{55.47} & \vsrev{9.26} & \vsrev{64.73} \\
OmniZip~\cite{omnizip2025} & 5 & 37.48 & 31.80 & 45.65 & 42.04 & \vsrev{67.40} & \vsrev{7.42} & \vsrev{74.82} \\
OmniSelect~\cite{omniselect2026} & 5 & 36.00 & 30.60 & 42.81 & 40.25 & \vsrev{77.60} & \vsrev{5.39} & \vsrev{82.99} \\
OmniPack~\cite{omnipack2026} & 5 & \underline{41.02} & 31.80 & 48.24 & \underline{48.90} & \vsrev{58.57} & \vsrev{9.79} & \vsrev{68.36} \\
\multicolumn{9}{@{}>{\columncolor{apacktablegroup}[0pt][0pt]}l@{}}{\tabgroup{Fine-tuned LLM + jointly trained compression}} \\
Pooling & 5 & 38.30 & 29.80 & 46.15 & 43.14 & \vsrev{59.13} & \vsrev{9.86} & \vsrev{68.99} \\
Cross-attn & 5 & 40.32 & 31.00 & 49.75 & 45.44 & \vsrev{50.30} & \vsrev{10.95} & \vsrev{61.25} \\
OmniZip-FT~\cite{omnizip2025} & 5 & 39.31 & 30.30 & 48.58 & 46.14 & \vsrev{54.95} & \vsrev{9.28} & \vsrev{64.23} \\
OmniSIFT-FT~\cite{omnisift2026} & 5 & 40.83 & \underline{32.90} & \textbf{53.68} & 48.21 & \vsrev{43.38} & \vsrev{10.28} & \vsrev{\underline{53.67}} \\
MambaMia~\cite{mambamia2025} & 5 & 38.75 & 31.60 & 48.24 & 45.39 & \vsrev{49.53} & \vsrev{12.55} & \vsrev{62.08} \\
\multicolumn{1}{@{}>{\columncolor{apackours}[0pt][\tabcolsep]}l}{\method} & \multicolumn{1}{>{\columncolor{apackours}}c}{5} & \multicolumn{1}{>{\columncolor{apackours}}c}{\textbf{43.16}} & \multicolumn{1}{>{\columncolor{apackours}}c}{\textbf{35.70}} & \multicolumn{1}{>{\columncolor{apackours}}c}{\underline{53.26}} & \multicolumn{1}{>{\columncolor{apackours}}c}{\textbf{52.02}} & \multicolumn{1}{>{\columncolor{apackours}}c}{\vsrev{37.68}} & \multicolumn{1}{>{\columncolor{apackours}}c}{\vsrev{9.15}} & \multicolumn{1}{>{\columncolor{apackours}[\tabcolsep][0pt]}c@{}}{\vsrev{\textbf{46.84}}} \\
\bottomrule
\end{tabular}
\end{table*}
\label{sec:relevance}
Query-Steered Scan Relevance is the decay-free implicit attention of QAV-Mamba with the question as the reader~\cite{jiang2026stateful}.
Token $i$ is scored by how strongly it writes along the directions in which the question reads:
\begin{equation}
  r_i = \frac{1}{JG}\sum_{j=1}^{J}\sum_{g=1}^{G}\big|\,\bar\Delta_{i,g}\, B_{i,g}^{\top} C_g(q_j)\,\big| ,
  \label{eq:score}
\end{equation}
where $\bar\Delta_{i,g}$ is the mean step of head group $g$.
Without the decay, the question reaches the whole stream (\Cref{fig:motivation}).
From \cref{eq:score} and the scan, each segment gets three scores,
\begin{equation}
  \begin{aligned}
    I_{s,m}&=\tfrac12\big(\mathrm{mean}_b\,\bar r_{b}+\max_b\,\bar r_{b}\big),\\
    R_s&=\tfrac{1}{G}\textstyle\sum_{g=1}^{G}\big|\cos\big(\bar B^{V}_{s,g},\bar C^{A}_{s,g}\big)\big|,
  \end{aligned}
  \label{eq:segscores}
\end{equation}
where $\bar r_b$ is the mean $r_i$ of group $(s,m)$ in quarter $b$ of $s$, and $\bar B^{V}_{s,g}$ and $\bar C^{A}_{s,g}$ are the segment means of the video write and audio read directions.
$I_{s,V}$ and $I_{s,A}$ measure video and audio relevance to the question, while $R_s$ measures the directional similarity between video writes and audio reads.

\subsection{Budget Allocation}
\label{sec:budget}
We split the output budget $K$ into quotas $K_{s,m}$ at two levels, segment and modality (\Cref{fig:overview}).
\par\noindent\textbf{Segment level.} At inference, we allocate $K$ tokens across segments by question--visual relevance:
\begin{equation}
  p_s\propto\max(I_{s,V},0).
  \label{eq:segprior}
\end{equation}
We set $K_s=\min(N_s,\max(K^{\min}_s,\beta p_s))$, where $K^{\min}_s$ reserves one token per modality.
We choose $\beta$ so that $\sum_s K_s=K$ and use uniform $p_s$ during training.
\par\noindent\textbf{Modality level.} Audio receives $K_A=K N_Aw_A/(N_Aw_A+N_Vw_V)$ tokens with the audio priority $w_A$ ($w_V=1$), clipped to fit  $K_s$. $K_A$ is spread over segments with weights $a_s$ that follow audio question relevance, lowered by the audio--video alignment $R_s$,
\begin{equation}
  a_s=a^0_s(1-\lambda_R R_s),\quad a^0_s=\frac{N_{s,A}I_{s,A}}{N_{s,A}I_{s,A}+N_{s,V}I_{s,V}},
  \label{eq:avsplit}
\end{equation}
with $\lambda_R=0.1$. Segment $s$ gets $K_{s,A}\propto a_s$ audio tokens under the same bounds, with $\sum_s K_{s,A}=K_A$, and video takes $K_s-K_{s,A}$.
As shown in \Cref{fig:motivation}, removing the decay allows the question to reach both audio and video, enabling $a^0_s$ to allocate the budget of each segment based on the relevance of each modality.
The shared scan captures audio--video alignments through a recurrent state, consistent with the stronger cross-modal alignment in \Cref{fig:motivation}.
We use $R_s$ to lower the local audio weight when audio overlaps with video, redistributing the fixed budget $K_A$ across segments.
Each quota is rounded down, and the remaining tokens go to the quotas with the largest remainders.
In each group, the $K_{s,m}$ tokens with the highest $r_i$ become anchors.
Training uses Gumbel noise~\cite{jang2017gumbel} and a straight-through estimator~\cite{bengio2013ste}.

\subsection{Context-Preserving Anchor Token Merging}
\label{sec:merge}
VT-Mamba scans each video patch position of $H$ over four-step windows (4\,s at 2\,FPS), adding the local temporal context that sparse selection misses. Audio keeps its QAV-Mamba features $H$.
Let $\ell_i$ be the resulting feature and $\mathcal{A}_{s,m}$ the anchors of group $(s,m)$.
Each anchor is assigned to itself, while each non-anchor token is assigned to the most similar anchor in its group according to $\pi(i)=\arg\max_{a\in\mathcal{A}_{s,m}}\cos(\ell_i,\ell_a)$.
Each anchor then aggregates the features of its assigned tokens as:
\begin{equation}
  z_a=\sum_{i:\pi(i)=a} w_{ai}\,\ell_i,\qquad w_{ai}\propto\exp\big(\cos(\ell_i,\ell_a)/\tau\big),
  \label{eq:merge}
\end{equation}
with $\tau=0.5$.
The output $z_a$ is multiplied by the straight-through selection mask, so the answer loss reaches the scores.
Merging thus keeps the content of unselected tokens in the $K$ outputs instead of discarding it.

\newskip\omacTFS\omacTFS=\textfloatsep\newskip\omacDTFS\omacDTFS=\dbltextfloatsep
\setlength{\dbltextfloatsep}{12pt plus 2pt minus 2pt}\setlength{\textfloatsep}{12pt plus 2pt minus 2pt}\section{Experiments}
\label{sec:experiments}
\setcounter{dbltopnumber}{2}\setcounter{topnumber}{2}%

\subsection{Setup}
\label{sec:setup}
\begin{table*}[t]
\centering
\tabfont\setlength{\tabcolsep}{2.1pt}
\definecolor{apacktablegroup}{HTML}{F1F3F5}\definecolor{apackfull}{HTML}{EFEAE7}\definecolor{apackours}{HTML}{E9F2FF}
\definecolor{apacktablegroup}{HTML}{F1F3F5}%
\caption{Accuracy (\%) by question audio type on OmniVideoBench and LVOmniBench using Qwen2.5-Omni-7B.}
\label{tab:audio-type}
\begin{tabularx}{\textwidth}{@{}>{\raggedright\arraybackslash}p{.10\textwidth}>{\centering\arraybackslash}p{.045\textwidth}*{9}{>{\raggedleft\arraybackslash}X}@{}}
\toprule
\multirow{2}{*}{Method} & \multirow{2}{*}{$R$ (\%)} & \multicolumn{4}{c}{OmniVideoBench$\uparrow$} & \multicolumn{4}{c}{LVOmniBench$\uparrow$} & \multirow{2}{*}{Avg.\ (\%)$\uparrow$} \\
\cmidrule(lr){3-6}\cmidrule(lr){7-10}
 & & Speech & Sound & Music & All & Speech & Sound & Music & All & \\
\midrule
\rowcolor{apackfull}Full tokens & 100 & 37.66 & 36.73 & 34.07 & 37.20 & 34.21 & 40.35 & 40.88 & 35.80 & 100.00 \\
\rowcolor{apacktablegroup}\multicolumn{11}{@{}l}{\tabgroup{Fine-tuned LLM + training-free compression}} \\
Random & 5 & 28.61 & \underline{34.69} & 29.67 & 29.60 & 29.36 & 39.47 & 35.77 & 31.36 & 83.59 \\
OmniZip & 5 & 31.23 & \textbf{35.37} & 30.77 & 31.80 & 29.75 & 37.72 & 34.31 & 31.26 & 86.41 \\
\rowcolor{apacktablegroup}\multicolumn{11}{@{}l}{\tabgroup{Fine-tuned LLM + jointly trained compression}} \\
Pooling & 5 & 29.40 & 32.65 & 28.57 & 29.80 & 30.01 & 35.09 & 34.31 & 31.16 & 83.58 \\
Cross-attn & 5 & 30.18 & 33.33 & 34.07 & 31.00 & \underline{31.45} & 33.33 & 35.77 & 32.25 & 86.71 \\
OmniZip-FT & 5 & 29.53 & 31.29 & \underline{35.16} & 30.30 & 30.41 & \textbf{41.23} & \textbf{39.42} & \underline{32.84} & 86.59 \\
OmniSIFT-FT & 5 & \underline{32.02} & 34.01 & \textbf{38.46} & \underline{32.90} & 28.83 & \textbf{41.23} & 35.04 & 31.07 & \underline{87.61} \\
MambaMia & 5 & 30.97 & 33.33 & 34.07 & 31.60 & 30.14 & \underline{40.35} & 34.31 & 31.85 & 86.96 \\
\rowcolor{apackours}\method & 5 & \textbf{36.09} & 34.01 & \underline{35.16} & \textbf{35.70} & \textbf{34.86} & \textbf{41.23} & \underline{37.96} & \textbf{36.00} & \textbf{98.26} \\
\bottomrule
\end{tabularx}
\par\vspace{2pt}{\tabnote\raggedright \avgnew{Avg.: All accuracy as a percentage of full tokens, averaged over the two benchmarks.}\par}%

\par\vspace{3pt}%

\end{table*}
\paragraph{Benchmarks.}
\avgnew{We evaluate on six audio--visual QA benchmarks: DailyOmni~\cite{dailyomni2025} (DO), AVUT~\cite{avut2025}, WorldSense~\cite{worldsense2025} (WS), and three long-video benchmarks: OmniVideoBench~\cite{omnivideobench2025} (OVB), LVOmniBench~\cite{lvomnibench2026}, and Video-MME~\cite{videomme2025}.}
Methods share input and prompt settings within each benchmark.
LVOmniBench uses its official prompt.
The others use the lmms-eval multiple-choice template~\cite{lmmseval2024} (see supplementary material).
We also evaluate captioning on the video-SALMONN 2 test set~\cite{tang2025videosalmonn2}.%

\paragraph{Implementation details.}
\label{sec:training}
We train \method\ on Qwen2.5-Omni-7B and 3B~\cite{omni2025qwen} with frozen encoders, sampling videos at 2\,FPS with up to 128 frames. Images and evaluation frames use $100{,}352$ pixels. The alignment stage trains only the compression module with the LLM frozen to initialize its outputs for the LLM input space, using learning rate $10^{-4}$ on 283K PixMo-Cap~\cite{deitke2025molmo} image captions, then 150K Molmo2-Cap~\cite{clark2026molmo2} captions and OmniVideo-100K~\cite{cai2026omnivideo100k} QA pairs. The joint stage then trains both with $10^{-5}$ on 335K samples from Molmo2-Cap, LLaVA-Video-178K~\cite{zhang2024llavavideo} and Molmo2-CapQA.

\avgnew{For evaluation, videos use at most 128 frames, or 768 for Video-MME, and audio is cut at 300\,s as is common. \Cref{fig:long-video} instead uses the full audio track.
The total retention ratio $R$ is about 5\% for every method, and 3B is also evaluated at 10\% and 25\%. OmniPack is calibrated to the decoder prefill FLOPs of \method. The audio priority $w_A$ splits each segment budget between audio and video.
We report the decoder prefill TFLOPs and the mean peak reserved GPU memory, measured on RTX A6000 GPUs}.

\begin{figure}[!t]
  \centering

  \captionsetup[subfigure]{
    justification=centering,
    singlelinecheck=false,
    skip=2pt,
    margin={0.09\linewidth,0pt}
  }

  \begin{subfigure}[t]{\linewidth}
    \centering
    \includegraphics[width=0.96\linewidth]%
      {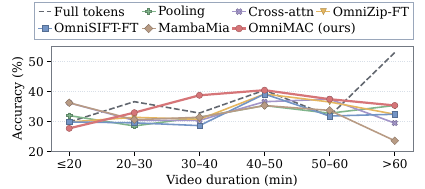}
    \caption{LVOmniBench}
    \label{fig:duration-a}
  \end{subfigure}

  \begin{subfigure}[t]{\linewidth}
    \centering
    \includegraphics[width=0.96\linewidth]%
      {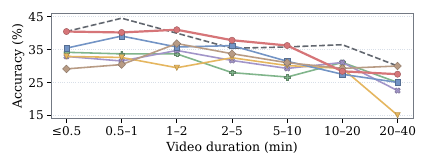}
    \caption{OmniVideoBench}
    \label{fig:duration-b}
  \end{subfigure}

  \caption{Accuracy by video duration on (a) LVOmniBench and (b) OmniVideoBench. Ours leads or ties beyond 20 min in (a).}
  \label{fig:duration}
\end{figure}%
\paragraph{Baselines.}
We compare three groups. (i) \emph{Training-free} methods are applied to an LLM fine-tuned in our joint stage without compression. We test Random, OmniSelect~\cite{omniselect2026}, OmniZip~\cite{omnizip2025} and OmniPack~\cite{omnipack2026}. (ii) \emph{Attention and pooling} methods are jointly trained with the LLM. We use Pooling, Cross-attn, OmniZip and OmniSIFT~\cite{omnisift2026}. For fine-tuned OmniZip and OmniSIFT, we call them OmniZip-FT and OmniSIFT-FT. Cross-attn lets $K$ queries pooled from each 2-s single-modality chunk attend to its $N$ tokens, and Self-attn ($N{+}K$) reuses its weights. (iii) The \emph{state-space model} MambaMia~\cite{mambamia2025} scans video selectively, with audio adapted from its official code. Pooling, Cross-attn and MambaMia add an alignment stage for their separate audio modules. OmniZip-FT and OmniSIFT-FT share one module across modalities and use the joint stage only. \method\ compresses both modalities with one module that scans the interleaved audio--visual stream, so its alignment stage does not need audio alignment.

\begin{table}[t]
\centering\tabfont\setlength{\tabcolsep}{4pt}
\definecolor{apacktablegroup}{HTML}{F1F3F5}\definecolor{apackfull}{HTML}{EFEAE7}\definecolor{apackours}{HTML}{E9F2FF}
\caption{Accuracy (\%) on OmniVideoBench by audio--visual evidence distance $d_{AV}$ using Qwen2.5-Omni-7B at 5\% retention.}
\label{tab:av-distance}
\begin{tabularx}{\linewidth}{@{}X*{4}{r}@{}}
\toprule
\multirow{2}{*}{Method} & \multicolumn{4}{c@{}}{$d_{AV}$}\\
\cmidrule(l){2-5}
 & 0\,s & 1--10\,s & 11--45\,s & $>$45\,s\\
\midrule
\rowcolor{apackfull}Full tokens & 39.60 & 38.91 & 38.67 & 36.47\\
Random & 30.69 & 28.03 & 32.04 & 28.24\\
Pooling & 31.68 & 29.71 & 34.25 & 25.88\\
Cross-attn & 27.72 & 30.96 & 30.39 & 30.00\\
\rowcolor{apacktablegroup}\multicolumn{5}{@{}l}{\tabgroup{Local window}}\\
OmniZip-FT & 31.68 & 32.22 & 29.28 & 28.82\\
OmniSIFT-FT & 30.69 & \underline{37.24} & \underline{36.46} & \underline{30.59}\\
OmniSelect & 31.68 & 30.54 & 33.15 & 28.82\\
\rowcolor{apacktablegroup}\multicolumn{5}{@{}l}{\tabgroup{Global selection}}\\
OmniPack & \underline{32.67} & 31.38 & 33.70 & \textbf{31.18}\\
\rowcolor{apacktablegroup}\multicolumn{5}{@{}l}{\tabgroup{Selective scan}}\\
MambaMia & 28.71 & 33.05 & 31.49 & \textbf{31.18}\\
\rowcolor{apackours}\method & \textbf{33.66} & \textbf{41.00} & \textbf{37.02} & \textbf{31.18}\\
\bottomrule
\end{tabularx}
\end{table}
\begin{figure*}[t]
  \centering

  \includegraphics[width=\textwidth]{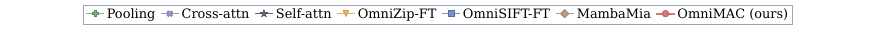}\par

  \captionsetup[subfigure]{
    justification=centering,
    singlelinecheck=false,
    skip=2pt
  }

  \begin{subfigure}[t]{0.294\textwidth}
    \centering
    \includegraphics[width=\linewidth]{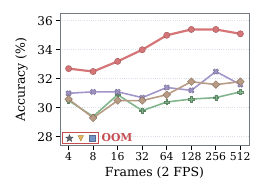}
    \captionsetup{margin={0.20\linewidth,0pt}}
    \caption{Accuracy}
    \label{fig:long-video-a}
  \end{subfigure}\hfill
  \begin{subfigure}[t]{0.350\textwidth}
    \centering
    \includegraphics[width=\linewidth]{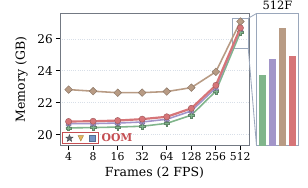}
    \caption{Memory}
    \label{fig:long-video-b}
  \end{subfigure}\hfill
  \begin{subfigure}[t]{0.350\textwidth}
    \centering
    \includegraphics[width=\linewidth]{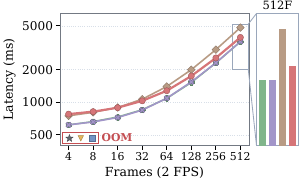}
    \caption{Latency}
    \label{fig:long-video-c}
  \end{subfigure}

  \caption{Scaling input frames on OmniVideoBench (5\% retention) with the full audio track. (a) Accuracy, (b) mean peak memory and (c) latency (log scale), with the 512-frame values enlarged on the right. Red boxes mark methods that run out of memory from 4 frames: Self-attn, OmniSIFT-FT and OmniZip-FT. \avgnew{The scan of \method\ costs $O(N)$, narrowing its gap to lighter methods with more frames.}}
  \label{fig:long-video}
\end{figure*}%
\subsection{Main Results}
\label{sec:main}
\avgnew{On 3B (\Cref{tab:main-3b}), \method\ is the most accurate on all five benchmarks at 5\% and on four of five at 10\% and 25\%, so its advantage holds across compression ratios.
It also exceeds EchoingPixels~\cite{echoingpixels2025}, a strong low-budget method, on Video-MME~\cite{videomme2025} by 1.7 and 0.7\%p at 5\% and 10\%.
Its margin over training-free methods is widest at 5\%, showing its strength under strong compression.}
\avgnew{On Qwen2.5-Omni-7B (\Cref{tab:main-7b}), \method\ outperforms both training-free and jointly trained compression methods overall.
As the jointly trained methods share our training recipe, the gain comes from how our method scans and scores the stream.
Joint training helps under strong compression~\cite{zhang2025xcomp}, as OmniZip-FT beats OmniZip on three of four benchmarks.
Evaluated only down to 30\% retention, OmniSelect falls up to 5.02\%p below Random at 5\%, as it spends most of the budget on a few 2-s groups.}
\avgnew{On the video-SALMONN~2 test set, our method achieves the lowest error rate among compression methods on both backbones. Its margin is largest at 5\%, so it best preserves captions under strong compression.}

\setcounter{topnumber}{1}%
\begin{table}[t]
\caption{Efficiency on OmniVideoBench (Qwen2.5-Omni-7B).}
\label{tab:efficiency}
\centering
\definecolor{ours}{RGB}{232,242,250}
\definecolor{apacktablegroup}{HTML}{F1F3F5}
\tabfont%
\begin{tabularx}{\linewidth}{@{}X*{5}{r}@{}}
\toprule
\multirow{3}{*}{Method} & \multicolumn{2}{c}{Quality} & \multicolumn{3}{c}{Efficiency} \\
\cmidrule(lr){2-3}\cmidrule(l){4-6}
 & Acc. & $R$ & TFLOPs & Latency & Memory \\
 & (\%) & (\%) & & (ms) & (GB) \\
\midrule
Full tokens & 37.20 & 100 & 266.31 & 3518 & 27.42 \\
\rowcolor{apacktablegroup}\multicolumn{6}{@{}l}{\tabgroup{Fine-tuned LLM + training-free compression}} \\
Random & 29.60 & 5 & 10.01 & 1269 & 20.47 \\
OmniZip~\cite{omnizip2025} & 31.80 & 5 & 11.57 & 1439 & 32.50 \\
OmniSelect~\cite{omniselect2026} & 30.60 & 5 & 9.86 & 2674 & 22.92 \\
OmniPack~\cite{omnipack2026} & 31.80 & 5 & 11.84 & 1383 & 22.62 \\
\rowcolor{apacktablegroup}\multicolumn{6}{@{}l}{\tabgroup{Fine-tuned LLM + jointly trained compression}} \\
Pooling & 29.80 & 5 & 10.34 & 1296 & 20.47 \\
Cross-attn & 31.00 & 5 & 10.34 & 1316 & 20.67 \\
Self-attn & 32.30 & 5 & 10.95 & 1391 & 23.61 \\
OmniZip-FT~\cite{omnizip2025} & 30.30 & 5 & 11.46 & 1416 & 30.70 \\
OmniSIFT-FT~\cite{omnisift2026} & \underline{32.90} & 5 & 10.05 & 1450 & 32.52 \\
MambaMia~\cite{mambamia2025} & 31.60 & 5 & 9.28 & 1763 & 21.09 \\
\multicolumn{1}{@{}>{\columncolor{ours}[0pt][\tabcolsep]}l}{\method} & \multicolumn{1}{>{\columncolor{ours}}r}{\textbf{35.70}} & \multicolumn{1}{>{\columncolor{ours}}r}{5} & \multicolumn{1}{>{\columncolor{ours}}r}{10.01} & \multicolumn{1}{>{\columncolor{ours}}r}{1463} & \multicolumn{1}{>{\columncolor{ours}[\tabcolsep][0pt]}r@{}}{20.85} \\
\bottomrule
\end{tabularx}

\end{table}%
\subsection{Long Videos}
\label{sec:long}
Over both long-video benchmarks (\Cref{tab:audio-type}), \method\ stays close to full tokens, at 98.26\% of their accuracy on average.
\begin{figure}[t]
  \centering
  \includegraphics[width=0.8\columnwidth]{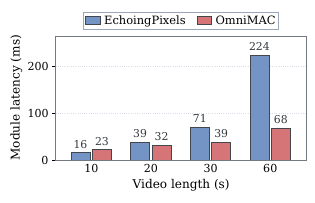}%
  \vspace{-2mm}
  \caption{Compression module latency by video length on Qwen2.5-Omni-3B at 20\% retention. We compare the selective scan of \method\ with the global attention of EchoingPixels.}
  \label{fig:echo-latency}
\end{figure}%
On LVOmniBench (\Cref{tab:audio-type}), it reaches 36.0\%, on par with full tokens and 3.2\%p above \avgnew{OmniZip-FT, the next-best method.}
Beyond 20 minutes (\Cref{fig:duration}), it matches or exceeds every other compression method in each bin, keeping evidence over long videos.
\avgnew{OVB annotates the time and modality of each reasoning step, and we label 691 questions from these times after checking them by hand and with Whisper~\cite{radford2023robust} transcripts (\Cref{tab:av-distance}; see supplementary material).}
We define the audio--visual evidence distance $d_{AV}$ of a question as the largest gap from an evidence step to the nearest step of the other modality.
\avgnew{Our method is the most accurate compression method in every bin, finding audio--visual evidence that local-window methods miss.
With question-conditioned decay-free relevance, ours stays above the selective-scan method MambaMia up to 45\,s.}

\subsection{Comparison of Compression Methods}
\label{sec:efficiency}
\paragraph{Accuracy.}
\avgnew{Most evaluations cut audio at 300\,s, so we also test the full audio track (\Cref{fig:long-video}a), where} \method\ is the most accurate at every frame count from 4 to 512.
\avgnew{MambaMia also improves with more frames but stays 3.3\%p lower than ours at 512 frames, as it scans each modality separately.}
At 128 frames (\Cref{tab:efficiency}), ours reaches 35.70\%, closest to full tokens, \avgnew{outperforming the local-window methods on these long videos by at least 2.80\%p.}

\paragraph{Efficiency.}
Without the audio limit (\Cref{fig:long-video}b,c),
every method has to process the whole audio--visual stream, where our linear-time scan pays off.
OmniZip-FT and OmniSIFT-FT then run out of memory from 4 frames, as their official code builds the full attention map of the long audio input. So does the quadratic Self-attn.
\avgnew{At 512 frames, \method\ is 19\% faster than MambaMia and uses less memory, as it scans both modalities in one pass.
Cross-attn compresses each 2-s chunk alone with the fused SDPA kernel of PyTorch and stays lighter. Yet our extra latency over it narrows to only 9\% at 512 frames with at most 0.2\,GB more memory. At 512 frames, ours is 3.5\%p more accurate.}

\avgnew{The common 300-s audio limit (\Cref{tab:efficiency}) keeps every method, including full tokens, within memory. Against full tokens, our method cuts decoder prefill FLOPs by 26.6$\times$ and latency by 2.4$\times$ while keeping 96\% of full-token accuracy.
OmniSelect also uses the question but is 1.8$\times$ slower with its external AudioCLIP~\cite{guzhov2022audioclip} model, while ours uses its scan parameters.
OmniSIFT-FT still uses 56\% more memory than ours at similar latency.}
\avgnew{Our method also stays 17\% faster than MambaMia with less memory.
\setcounter{topnumber}{2}\afterpage{\begin{table}[t]
\centering
\begingroup\tabfont
\definecolor{ours}{RGB}{232,242,250}
\setlength{\tabcolsep}{3pt}
\caption{\chg{Module ablations on OVB at 32 and 128 frames.}}
\label{tab:matched-components}\label{tab:module-composition}\label{tab:module-contrasts}
\begin{tabularx}{\linewidth}{@{}Xcc*{4}{r}@{}}
\toprule
 & \multicolumn{2}{c}{Component} & \multicolumn{2}{c}{Prefill FLOPs} & \multicolumn{2}{c@{}}{Accuracy}\\
\cmidrule(lr){2-3}\cmidrule(lr){4-5}\cmidrule(l){6-7}
Method & QAV & VT & 32F & 128F & 32F & 128F\\
\midrule
Full tokens & -- & -- & 100 & 100 & 36.20 & 37.20\\
QAV-Mamba only & $\checkmark$ & -- & 4.88 & 3.76 & \textbf{34.70} & \underline{34.70}\\
VT-Mamba only$^{\dagger}$ & -- & $\checkmark$ & 4.88 & 3.76 & 32.00 & 33.90\\
\rowcolor{ours}\method & $\checkmark$ & $\checkmark$ & 4.88 & 3.76 & \underline{34.60} & \textbf{35.70}\\
\leavevmode\quad w/o merging$^{\ddagger}$ & $\checkmark$ & $\checkmark$ & 4.88 & 3.76 & 33.40 & 33.30\\
\leavevmode\quad w/o decay-free$^{\S}$ & $\checkmark$ & $\checkmark$ & -- & 3.76 & -- & 33.20\\
\bottomrule
\end{tabularx}
\par\vspace{2pt}{\tabnote\raggedright Accuracy (\%), prefill FLOPs (\% of Full). QAV/VT: QAV-/VT-Mamba. $^{\dagger}$Uniform segment budgets. $^{\ddagger}$Only anchors are kept. \chg{$^{\S}$Decayed relevance.}\par}
\endgroup

\end{table}%
\begin{figure}[t]
\centering
\captionsetup[subfigure]{skip=0pt}
\begin{subfigure}{\linewidth}\centering
\vspace{2mm}
\includegraphics[width=0.92\linewidth,trim=0 162 0 40,clip]{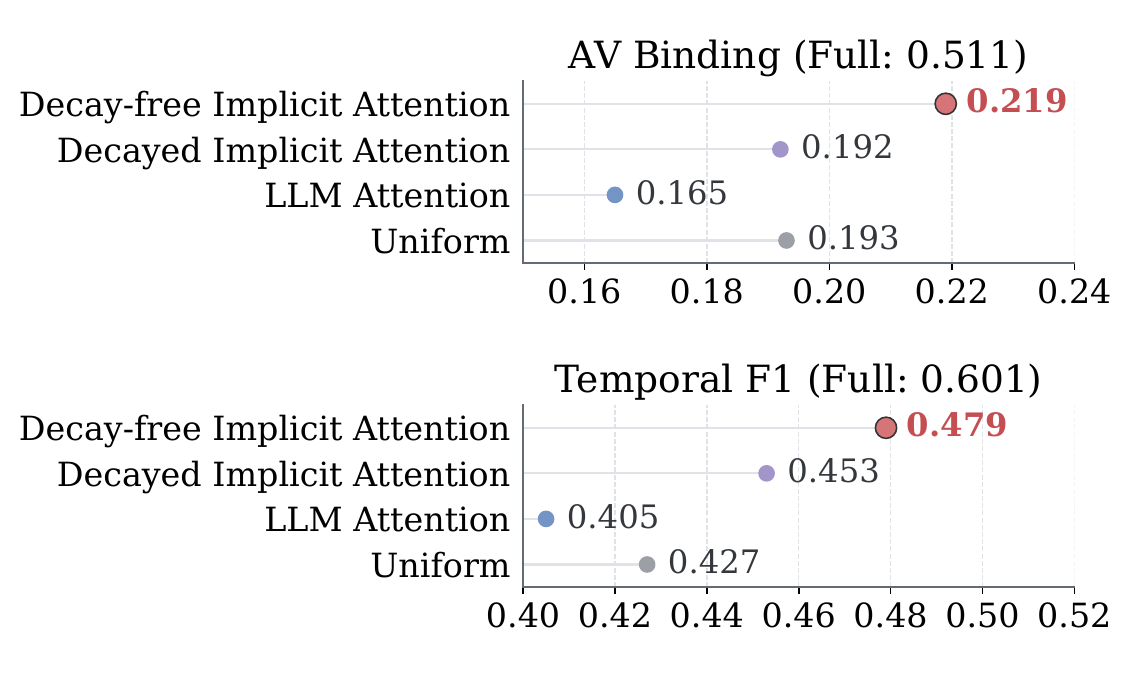}
\caption{AV-binding accuracy}\label{fig:tca-selection-a}
\end{subfigure}\par\vspace{1pt}
\begin{subfigure}{\linewidth}\centering
\includegraphics[width=0.92\linewidth,trim=0 0 0 190,clip]{figures/Fig7_TCA.pdf}
\caption{Temporal F1}\label{fig:tca-selection-b}
\end{subfigure}
\caption{Selection-score ablation on TCA-Bench~\cite{tcabench2026}. Each score keeps its top 25\% of tokens; GPT-4.1 judges the captions.}

\label{fig:tca-selection}
\end{figure}%
\begin{figure}[t]
  \centering

  \includegraphics[width=\linewidth]
    {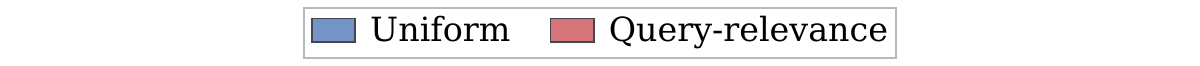}\par

  \captionsetup[subfigure]{
    justification=centering,
    singlelinecheck=false,
    skip=2pt
  }

  \begin{subfigure}[t]{0.5\linewidth}
    \centering
    \includegraphics[width=0.95\linewidth]%
      {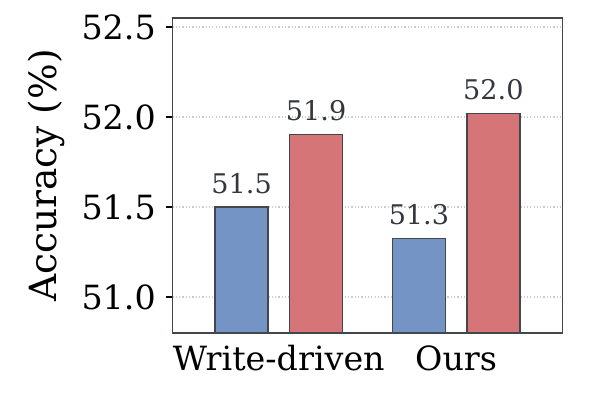}
    \captionsetup{margin={0.214\linewidth,0pt}}
    \caption{AVUT}
    \label{fig:avut-budget-a}
  \end{subfigure}%
  \begin{subfigure}[t]{0.5\linewidth}
    \centering
    \includegraphics[width=0.95\linewidth]%
      {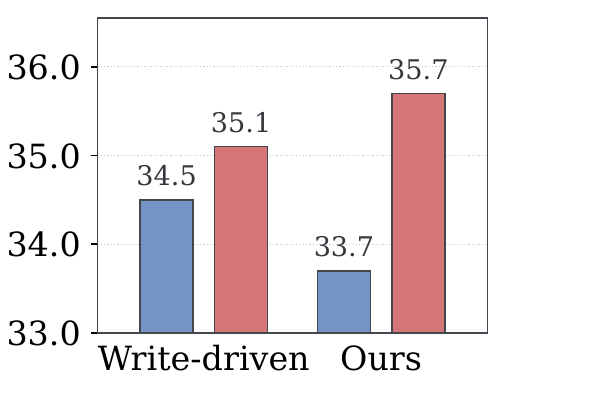}
    \captionsetup{margin={0pt,0.024\linewidth}}
    \caption{OmniVideoBench}
    \label{fig:avut-budget-b}
  \end{subfigure}
\vspace{-2mm}
  \caption{Accuracy on (a) AVUT and (b) OmniVideoBench with
    uniform and query-relevance segment budgets $K_s$, for the write-driven audio--video term and ours ($R_s$).
    All share the budget $K$.}
  \label{fig:avut-budget}
\end{figure}%
\begin{figure}[t]
\centering
\vspace{-2mm}
\includegraphics[width=.85\linewidth]{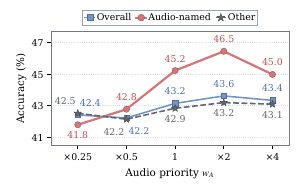}%
\vspace{-3mm}
\caption{WorldSense accuracy across five audio priorities $w_A$ ($w_V=1$, default $w_A=1$).
Audio-named questions (409/3,172) vary the most with $w_A$, while overall accuracy varies little.}
\label{fig:av-budget}
\end{figure}%
}%
We compare its scan with the global attention of EchoingPixels over the whole stream. As EchoingPixels has no public weights, we take its module latency from its paper and measure ours on a DailyOmni subset under its setting (\Cref{fig:echo-latency}; see supplementary material).}
\avgnew{At 20\% retention, our scan grows linearly with video length while global attention grows faster. Their gap thus widens with length up to 3.3$\times$ on 60-s.}

\subsection{Ablations}
\label{sec:ablation}
\paragraph{Modules.}
\Cref{tab:module-composition} turns off each module of a trained checkpoint on OVB. All variants keep the same token budget and prefill FLOPs.
At 128 frames, removing VT-Mamba or QAV-Mamba lowers accuracy by 1.00 and 1.80\%p, respectively, so QAV-Mamba, which decides the segments and tokens the question needs, matters more.
From 32 to 128 frames, the gain from QAV-Mamba shrinks by 0.80\%p while that from VT-Mamba grows by 1.10\%p. With more frames, VT-Mamba adds the local temporal context that sparse selection misses.
Dropping non-anchor tokens instead of merging them costs 2.40\%p, so merging keeps information that selection alone would discard. Scoring with the decay costs 2.50\%p, because decayed relevance fades for evidence far from the question.
On Nemotron-3-Nano-Omni~\cite{nemotron3nanoomni2026}, decay-free scores also select the best tokens (\Cref{fig:tca-selection}), suggesting that decay-free relevance is a better evidence score beyond our model.

\paragraph{Budget allocation.}
\label{sec:budget-exp}
\Cref{fig:avut-budget} pairs uniform or query-relevance segment budgets $K_s$ with two choices of $R_s$.
Ours gives less budget to audio that is redundant with the video, whereas a write-driven baseline uses audio alone with $R_s=1-w_s/(w_s+c_w)$, where $w_s$ and $c_w$ average the head-mean write $\omega_i=\Delta_i^2\|x_i\|^2\|B_i\|^2$ of audio tokens over segment $s$ and the whole video.
Query-relevance $K_s$ raises accuracy for both $R_s$ on both benchmarks, so query-relevance segment budgets help.
In \Cref{fig:av-budget}, $w_A$ shifts audio-named accuracy but barely changes overall WS accuracy, so $w_A=1$ needs little tuning.
\FloatBarrier

\section{Conclusion}
\label{sec:conclusion}
\avgnew{\method\ unifies audio--visual context modeling and token compression through a shared, question-conditioned state-space scan.
Its linear-time recurrence carries context across modalities and temporal segments, while decay-free scoring and anchor merging preserve question-relevant information.
Using only 5\% of tokens, it outperforms the compared compression methods overall.
It retains an average of 98.26\% of full-token accuracy across OmniVideoBench and LVOmniBench.
On OmniVideoBench with the 7B backbone, it cuts decoder prefill FLOPs by 26.6$\times$ and latency by 2.4$\times$.
These results highlight shared state-space compression as a scalable approach to preserving question-relevant audio--visual context under tight computational budgets.}

\FloatBarrier

{
    \small
    \bibliographystyle{ieeenat_fullname}
    \bibliography{main}
}

\clearpage
\appendix
\setcounter{figure}{0}
\setcounter{table}{0}
\renewcommand{\thefigure}{S\arabic{figure}}
\renewcommand{\thetable}{S\arabic{table}}
\crefname{appendix}{Section}{Sections}\Crefname{appendix}{Section}{Sections}
\crefname{subappendix}{Section}{Sections}\Crefname{subappendix}{Section}{Sections}
\setcounter{dbltopnumber}{2}
\setcounter{topnumber}{2}
\renewcommand{\dbltopfraction}{0.85}\renewcommand{\topfraction}{0.85}\renewcommand{\textfraction}{0.1}\renewcommand{\floatpagefraction}{0.8}
\textfloatsep=\omacTFS\dbltextfloatsep=\omacDTFS
\twocolumn[{\null\vskip .375in\begin{center}{\Large\bf OmniMAC: Query-Conditioned State-Space Scanning\\for Omnimodal Token Compression\\[4pt]\large Supplementary Material\par}\end{center}\vspace*{24pt}}]

\noindent
\revn{This document gives implementation details and additional results. It is organized as follows.}%

\smallskip
\noindent\begin{tabularx}{\columnwidth}{@{}lX@{}}
\textbf{\Cref{sec:supp-impl}} & Implementation details\\
\textbf{\Cref{sec:supp-bench}} & Evaluation setup\\
\textbf{\Cref{sec:supp-motivation}} & Motivation and evidence-distance analysis\\
\textbf{\Cref{sec:supp-main}} & Additional main results\\
\textbf{\Cref{sec:supp-efficiency}} & Additional efficiency results\\
\textbf{\Cref{sec:supp-sensitivity}} & Sensitivity\\
\textbf{\Cref{sec:supp-qualitative}} & Qualitative examples\\
\textbf{\Cref{sec:supp-taxonomy}} & Taxonomy of token compression methods\\
\textbf{\Cref{sec:supp-limitations}} & Limitations and Future Work %
\end{tabularx}\par

\section{Implementation Details}
\label{sec:supp-impl}

\subsection{Training recipe}
\label{sec:supp-training}

\revn{\Cref{tab:supp-recipe} lists the training stages, shared by the 7B and 3B models. The encoders stay frozen. The two alignment stages train only the compression module. The joint stage also trains the LLM on 335K samples from three datasets. All stages use AdamW~\cite{loshchilov2019decoupled} with a cosine schedule, 3\% warmup and gradient clipping at 1.0. The global batch is 128, and 256 in stage 1. Videos are sampled at 2\,FPS with at most 128 frames, and each frame or image has $100{,}352$ pixels.}
\revn{The alignment stages teach the new Mamba blocks to produce merged tokens that the frozen LLM can read. Stage 1 starts from single images, where QAV-Mamba only learns which tokens to keep within a frame. Stage 2 moves to video, so the scan also learns to compare segments over time and VT-Mamba learns the local temporal context. The joint stage then adapts the LLM to the merged tokens while both blocks keep learning.}

\noindent\revn{\textbf{PixMo-Cap}~\cite{deitke2025molmo} provides dense image captions transcribed from spoken descriptions. Its 283K captions initialize QAV-Mamba in alignment stage 1 (\Cref{tab:supp-recipe}).}

\noindent\revn{\textbf{Molmo2-Cap}~\cite{clark2026molmo2} provides long and detailed video captions. We use it in stage 2 and in the joint stage.}

\noindent\revn{\textbf{OmniVideo-100K}~\cite{cai2026omnivideo100k} provides audio--visual question--answer pairs with scripts and evidence chains. It forms the 150K samples of stage 2 together with Molmo2-Cap.}

\noindent\revn{\textbf{LLaVA-Video-178K}~\cite{zhang2024llavavideo} provides detailed captions and questions for 178K videos. The joint stage uses 100K of its samples with audio. The compared methods align their separate audio module on 99K of its captions in stage 0.}

\noindent\revn{\textbf{Molmo2-CapQA}~\cite{clark2026molmo2} provides question--answer pairs built from Molmo2 captions. The joint stage uses 100K pairs.}

\begin{table}[t]
\centering
\tabfont\setlength{\tabcolsep}{1.2pt}
\caption{Training stages of \method. A check mark denotes a module that is trained in that stage.}
\label{tab:supp-recipe}
\begin{tabular*}{\linewidth}{@{\extracolsep{\fill}}cllccc@{}}
\toprule
Stage & Data & Input & QAV & VT & LLM\\
\midrule
\multicolumn{6}{@{}l}{\tabgroup{Alignment} (learning rate $10^{-4}$)}\\
0$^{*}$ & LLaVA-Video-178K & Video+audio & -- & -- & --\\
1 & PixMo-Cap & Image & $\checkmark$ & -- & --\\
2 & Molmo2-Cap, OmniVideo-100K & Video+audio & $\checkmark$ & $\checkmark$ & --\\
\multicolumn{6}{@{}l}{\tabgroup{Joint} (learning rate $10^{-5}$)}\\
3 & \makecell[l]{Molmo2-Cap, Molmo2-CapQA,\\ LLaVA-Video-178K} & Video+audio & $\checkmark$ & $\checkmark$ & $\checkmark$\\
\bottomrule
\end{tabular*}
\par\vspace{1pt}{\tabnote\raggedright$^{*}$Only for the compared methods with a separate audio module.\par}
\end{table}

\begin{table}[t]
\centering
\tabfont\setlength{\tabcolsep}{3pt}
\caption{Hyperparameters of \method\ for the 7B and 3B models. Only the width and the retention differ between them.}
\label{tab:supp-hparams}
\begin{tabular*}{\linewidth}{@{\extracolsep{\fill}}ll@{}}
\toprule
Hyperparameter & Value\\
\midrule
\multicolumn{2}{@{}l}{\tabgroup{Mamba-2 blocks (QAV-Mamba, VT-Mamba)}}\\
Width / heads & 3584 / 56 (7B), 2048 / 32 (3B)\\
Head groups $G$ & 8\\
State size / convolution width & 128 / 4\\
VT-Mamba window & 4 steps (4\,s at 2\,FPS)\\
\multicolumn{2}{@{}l}{\tabgroup{Segments and budget}}\\
Segment / score bin & 2\,s / 0.5\,s\\
Segment prior $p_s$ (train / test) & uniform / $\propto\max(I_{s,V},0)$\\
Audio priority $w_A$ ($w_V=1$) & 1\\
Alignment weight $\lambda_R$ & 0.1\\
Retention $R$ at 5\% & 0.045 (7B), 0.05 (3B)\\
Minimum tokens per group $K^{\min}_s$ & 1\\
Merging temperature $\tau$ & 0.5\\
\bottomrule
\end{tabular*}
\end{table}

\subsection{Hyperparameters}
\label{sec:supp-hparams}
\Cref{tab:supp-hparams} lists the hyperparameters of \method\ that the main paper does not state.
\revn{QAV-Mamba and VT-Mamba are each a single Mamba-2 block with the width of the backbone.}
\revn{The question embedding $\bar q$ is the mean of the RMS-normalized LLM input embeddings of the question text in the last user turn. It covers the question, the options and the answer instruction. Video, audio and special tokens are excluded.}
\revn{Linear layers with bias compute $B_i$, $C_i$ and $\Delta_i$ of \cref{eq:qcond} from the concatenation of $u_i$ and $\bar q$.} As in Mamba-2~\cite{dao2024mamba2}, $B_i$ and $C_i$ then pass through a causal depthwise convolution of width 4 and a SiLU.
\revn{The read directions $C(q_j)$ of the question tokens in \cref{eq:score} use the same projection and convolution.}
\revn{$I_{s,V}$ is the video relevance of segment $s$ in \cref{eq:segscores}. The score bin is the quarter $b$ of a segment in that equation. $K^{\min}_s$ is the smallest quota of a non-empty group $(s,m)$ of segment $s$ and modality $m$.}

\begin{table}[t]
\centering
\tabfont\setlength{\tabcolsep}{2.5pt}
\caption{Evaluation benchmarks and video durations (s).}%
\label{tab:supp-bench}
\begin{tabular*}{\linewidth}{@{\extracolsep{\fill}}lrrrrr@{}}
\toprule
Benchmark & Videos & Questions & Mean & Min & Max \\
\midrule
DailyOmni      & 684   & 1,196 & 42.8    & 9 & 60       \\
WorldSense     & 1,662 & 3,172 & 141.1   & 16 & 657     \\
AVUT (AV-Human)& 691   & 1,734 & 69.0    & 5 & 919      \\
OmniVideoBench & 628   & 1,000 & 385.5   & 5 & 1,956    \\
LVOmniBench    & 275   & 1,014 & 2,076.0 & 613 & 5,482  \\
Video-MME      & 900   & 2,700 & 1,021.3 & 11 & 3,579   \\
FutureOmni$^{\dagger}$ & 922 & 1,034 & 163.6 & 1 & 1,066 \\
\midrule
video-SALMONN~2$^{*}$ & 483 & 483 & 50.9 & 31 & 60 \\
\bottomrule
\end{tabular*}
\par\vspace{1pt}{\tabnote\raggedright$^{\dagger}$Clips cut at the forecasting point, one per question. $^{*}$Captioning, one request per video.\par}
\end{table}
\subsection{Algorithm}
\label{sec:supp-alg}
\begin{algorithm}[t]
\caption{Compression module of \method}
\label{alg:omnimac}
\small
\raggedright\textbf{Input}: media tokens $x_1,\dots,x_N$, question $q$, retention $R$\\
\textbf{Output}: $K=\mathrm{round}(RN)$ merged tokens $z_a$
\begin{algorithmic}[1]
\State Order the tokens as $[V_1,A_1,\dots,V_S,A_S]$ by 2-s segment
\State $H\gets$ QAV-Mamba$(x\mid q)$ \Comment{\cref{eq:qcond,eq:ssm}}
\State $r_i\gets$ relevance of token $i$ \Comment{\cref{eq:score}}
\State $I_{s,V},I_{s,A},R_s\gets$ segment scores \Comment{\cref{eq:segscores}}
\State $K_s\gets\mathrm{Alloc}(p,K)$ \Comment{\cref{eq:segprior}}
\State $K_{s,A}\gets\mathrm{Alloc}(a,K_A)$, $K_{s,V}\gets K_s-K_{s,A}$ \Comment{\cref{eq:avsplit}}
\State $\mathcal{A}_{s,m}\gets$ top-$K_{s,m}$ tokens of group $(s,m)$ by $r_i$
\State $\ell\gets$ VT-Mamba$(H)$ for video, $\ell\gets H$ for audio
\State $z_a\gets$ merge of the tokens closest to anchor $a$ \Comment{\cref{eq:merge}}
\State \textbf{return} $\{z_a\}$, each at its latest member's position
\end{algorithmic}
\end{algorithm}
\revn{\Cref{alg:omnimac} summarizes the compression module. $\mathrm{Alloc}(p,K)$ splits $K$ tokens in proportion to $p$ within the bounds of each group, as in \Cref{sec:budget} of the main paper. It rounds each quota down and gives the remaining tokens to the largest remainders.}
\revn{In training, $p_s$ is uniform and Gumbel noise~\cite{jang2017gumbel} is added to $\log r_i$. The straight-through estimator~\cite{bengio2013ste} backpropagates through top-$K$.}

\subsection{Settings of the compared methods}
\label{sec:supp-retention-settings}
Every method except OmniPack is matched by the fraction of audio--visual tokens passed to the LLM.%

\paragraph{Training-free compression at 5\%.}
Random keeps 4.5\% of the joint audio--video tokens by uniform sampling with seed 0.
OmniSelect keeps 4.5\% with its score threshold 3.7 and the released AudioCLIP scoring checkpoint.
OmniZip drops 95.0\% of the audio tokens and 94.7\% of the video tokens, with context ratio 0.01 and group size 3.
\revn{OmniPack also prunes inside the LLM. Its keep ratio matches the prefill FLOPs of \method\ on each benchmark.}%

\paragraph{Jointly trained compression at 5\%.}
Pooling and Cross-attn keep 4.5\%. Cross-attn uses eight heads and at most 64 latents.
Self-attn keeps $K=\max(1,\lfloor0.05N\rfloor)$ tokens per modality and reuses the Cross-attn weights.
OmniZip-FT uses the OmniZip settings.
\revn{OmniSIFT-FT drops more audio than video tokens as in its paper, and its ratios are calibrated to match the mean prefill FLOPs of \method\ over the benchmarks.} %
\revn{MambaMia keeps one learned query per 24 video tokens and per 25 audio tokens. Its trained module fixes this ratio, so its retention is set nearly to 4.5\%.} %
\method\ keeps 4.5\% on the 7B model and 5\% on the 3B model.
\revn{For the 3B model at 10\% and 25\%, Random, OmniSelect and ours keep these ratios with the settings above.}
\revn{At 10\%, OmniZip drops 90.0\% of the audio and 89.5\% of the video tokens with context ratio 0.01. At 25\%, it drops 85\% of each modality with context ratio 0.05. Both use group size 3 and keep 10.3\% and about 25\% of the tokens in practice.} %
OmniPack is again calibrated to our prefill FLOPs.

\FloatBarrier

\section{Evaluation Setup}
\label{sec:supp-bench}
\begin{figure*}[t]
\noindent\begin{minipage}[t]{0.49\textwidth}\vspace{0pt}\tcbset{equal height group=supppromptA}
\begin{promptbox}{(a) System prompts}
\promptrole{WorldSense, AVUT, OmniVideoBench, LVOmniBench}
You are Qwen, a virtual human developed by the Qwen Team, Alibaba Group, capable of perceiving auditory and visual inputs, as well as generating text and speech. Please analyze the video carefully and select the most appropriate answer from the given options.\\[3pt]
\promptrole{DailyOmni, Video-MME}
You are Qwen, a virtual human developed by the Qwen Team, Alibaba Group, capable of perceiving auditory and visual inputs, as well as generating text and speech.
\end{promptbox}
\end{minipage}\hfill
\begin{minipage}[t]{0.49\textwidth}\vspace{0pt}\tcbset{equal height group=supppromptA}
\begin{promptbox}{(b) LVOmniBench}
Question: How many cookies does Daisy have?\\
Options:\\
A. 5\\
B. 3\\
C. 1\\
D. 2\\[\baselineskip]
Select the best answer from the options above. Directly provide the letter representing your choice (A/B/C/D) and nothing else. Do not include the full text of the option, do not provide any explanation.
\end{promptbox}
\end{minipage}\par\vspace{2pt}
\noindent\begin{minipage}[t]{0.49\textwidth}\vspace{0pt}\tcbset{equal height group=supppromptB}
\begin{promptbox}{(c) WorldSense and AVUT}
How many drums are shown in the video?\\
Options:\\
A. 2.\\
B. 3.\\
C. 1.\\
D. 0.\\
Answer with the option's letter from the given choices directly.
\end{promptbox}
\end{minipage}\hfill
\begin{minipage}[t]{0.49\textwidth}\vspace{0pt}\tcbset{equal height group=supppromptB}
\begin{promptbox}{(d) OmniVideoBench}
How many singers sing incorrectly?\\
Options:\\
A. 4\\
B. 6\\
C. 5\\
D. 3\\
Answer with the option letter only.
\end{promptbox}
\end{minipage}\par\vspace{2pt}
\noindent\begin{minipage}[t]{0.49\textwidth}\vspace{0pt}\tcbset{equal height group=supppromptC}
\begin{promptbox}{(e) DailyOmni}
Select the best answer to the following multiple-choice question based on the video. Respond with only the letter (A, B, C, or D) of the correct option.\\
Which audio event occurs simultaneously with the dragon holding a gun?\\
A. Gunshot\\
B. Heavy metal instrumental\\
C. Crowd cheering\\
D. `I got a gun\ldots' sung\\
Answer with the option's letter from the given choices directly.
\end{promptbox}
\end{minipage}\hfill
\begin{minipage}[t]{0.49\textwidth}\vspace{0pt}\tcbset{equal height group=supppromptC}
\begin{promptbox}{(f) Video-MME}%
Select the best answer to the following multiple-choice question based on the video and the subtitles. Respond with only the letter (A, B, C, or D) of the correct option.\\
How many pandas are on the swing?\\
A. 1.\\
B. 2.\\
C. 3.\\
D. 4.\\[\baselineskip]
Answer with the option's letter from the given choices directly.
\end{promptbox}
\end{minipage}
\caption{\revn{Evaluation prompts. (a) System prompts. (b)--(f) Template of each benchmark with one real question.}}%
\label{fig:supp-prompts}
\end{figure*}

\subsection{Benchmarks}
\label{sec:supp-bench-details}

\revn{We evaluate on seven multiple-choice audio--visual benchmarks and on audio--visual captioning with video-SALMONN~2 (\Cref{tab:supp-bench}).}
\revn{The audio track is always given to the model. Accuracy is computed over all questions.}

\begin{itemize}
\item \textbf{DailyOmni}~\cite{dailyomni2025} tests audio--visual temporal alignment in daily-life clips of up to 60\,s with six question types.
We use 1,196 of the 1,197 released questions after removing one duplicated (video, question) pair.
\item \textbf{WorldSense}~\cite{worldsense2025} pairs 1,662 audio--visual synchronized videos with 3,172 questions over 26 tasks, 8 domains and 67 subcategories. Its answers require both modalities.
\item \textbf{AVUT}~\cite{avut2025} is audio-centric and filters out questions answerable from the text alone. We use its AV-Human split.
\item \textbf{OmniVideoBench}~\cite{omnivideobench2025} contains 1,000 questions over 628 videos with 13 question types that require reasoning over both modalities on longer videos.
\item \textbf{LVOmniBench}~\cite{lvomnibench2026} has 1,014 questions of nine types over 275 videos of at least 10 minutes. Its questions ask about speech (763), music (137) or sound (114).
\item \revn{\textbf{Video-MME}~\cite{videomme2025} contains 2,700 four-option questions over 900 videos from 6 domains. Its videos are split evenly into short, medium and long groups of up to about 1\,h. We use all questions with audio and no subtitles.}%
\item \revn{\textbf{FutureOmni}~\cite{futureomni2026} asks for the next event from the preceding audio--visual context. It contains 1,034 multiple-choice questions over 922 videos, each cut at the forecasting point. We use it for the 3B models only (\Cref{sec:supp-main}).}
\item \revn{\textbf{video-SALMONN~2}~\cite{tang2025videosalmonn2} asks for a detailed caption of each of its 483 test videos, including the audio and its synchronization with the video.}
\revn{We report missed (Miss), incorrect or hallucinated (Hal) and total event rates.} %
\end{itemize}

\subsection{Input configuration}
\label{sec:supp-input}
\revn{All methods we run, including full tokens, use one harness with identical inputs and prompts.}
\revn{Video frames are uniformly sampled at 2\,FPS with at most 128 frames, which are spread evenly over longer videos.}
\revn{Each frame has at most $100{,}352$ pixels. The audio track is fed with the frames, and the Whisper~\cite{radford2023robust} feature extractor keeps its first 300\,s. Only the frame-scaling runs of \Cref{sec:suppl-ovb-tiled} use the full audio track.}
No subtitles are used.
\revn{Video-MME uses at most 768 frames. Its prompt and answer parser follow the lmms-eval~\cite{lmmseval2024} \texttt{videomme} task.} %
\revn{video-SALMONN~2 videos last at most 60\,s, so all frames at 2\,FPS and the full audio track are used.} %
\revn{GPT-4o-mini judges the captions because the official judge model is no longer available. Our error rates are therefore not comparable with published ones.}

\subsection{Prompt templates}
\label{sec:supp-prompts}
\revn{\Cref{fig:supp-prompts} shows the system prompts and one fixed multiple-choice template per benchmark, each with one real question.}
\revn{video-SALMONN~2 uses the caption request of its test set with the plain system prompt.}
\revn{The first system prompt is that of the official LVOmniBench evaluation code, and the second is the default Qwen2.5-Omni prompt~\cite{omni2025qwen} of the official DailyOmni script. LVOmniBench uses the template of its README~\cite{lvomnibench2026}. WorldSense and AVUT share a template that ends with the multiple-choice instruction of lmms-eval~\cite{lmmseval2024}, since AVUT releases no prompt. OmniVideoBench keeps the option labels of its released data. DailyOmni uses the Video-MME instruction of lmms-eval without its subtitle phrase, which Video-MME keeps although no subtitles are given. FutureOmni uses the six-option prompt of its official code. \tlred{Every multiple-choice template asks for the option letter only.}}

\begin{figure}[htbp]
  \centering
  \includegraphics[width=\linewidth]{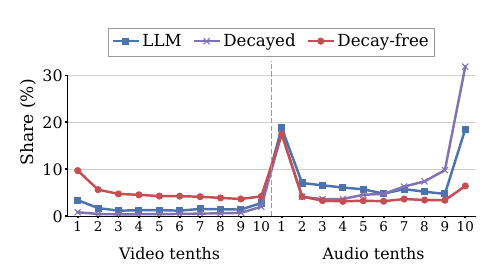}
  \caption{\revn{Share of the question's weight in each tenth of the video and audio tokens (Nemotron-3-Nano-Omni, 12 clips). Later tenths lie closer to the question.}}%
\label{fig:suppl-question-mass}
\end{figure}
\begin{table}[t]
\centering\tabfont\setlength{\tabcolsep}{4pt}
\caption{QA accuracy (\%) of \Cref{fig:motivation}(d) of the main paper by the time between evidence and question.}%
\label{tab:supp-fig2d}
\begin{tabular*}{\linewidth}{@{\extracolsep{\fill}}lrccc@{}}
\toprule
& & & \multicolumn{2}{c@{}}{Implicit attention}\\
\cmidrule(l){4-5}
Time (s) & Questions & LLM attention & Decayed & Decay-free\\
\midrule
0--60 & 77 & 68.83 & 54.55 & \textbf{79.22}\\
60--120 & 460 & \textbf{71.09} & 58.26 & 70.87\\
120--180 & 437 & 67.51 & 55.84 & \textbf{68.65}\\
180--240 & 275 & 62.91 & 56.73 & \textbf{67.64}\\
$\geq$240 & 516 & \textbf{63.37} & 50.78 & 62.60\\
\midrule
All & 1,765 & 66.57 & 55.07 & \textbf{67.76}\\
\bottomrule
\end{tabular*}
\end{table}
\section{Motivation and Evidence-Distance Analysis}
\label{sec:supp-motivation}

\subsection{Attention-map setup}
\label{sec:supp-motivation-setup}
\begin{figure*}[t]
  \centering
  \includegraphics[width=\linewidth]{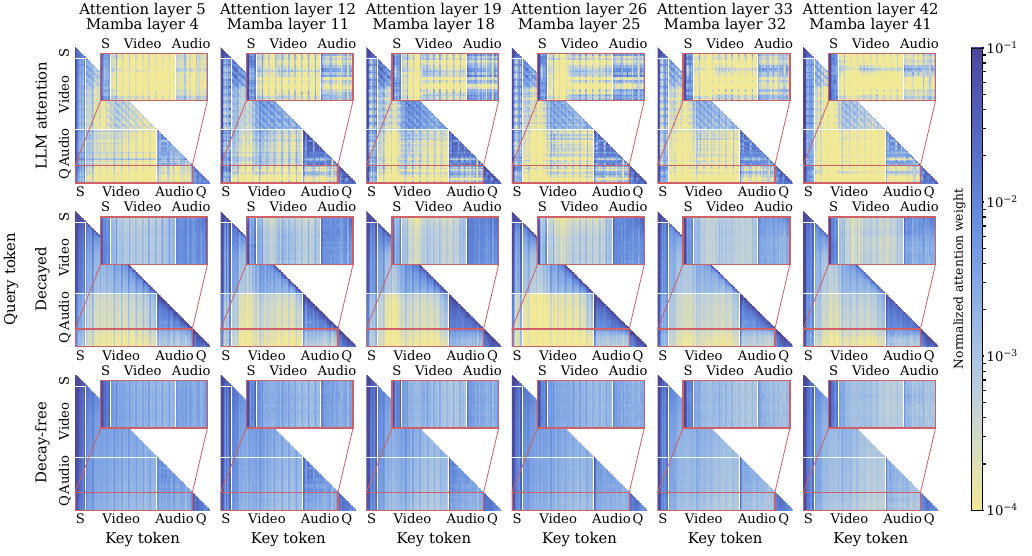}
  \caption{\revn{Attention maps of the clip in \Cref{fig:motivation} of the main paper at the six attention layers of Nemotron-3-Nano-Omni. Rows are query tokens and columns are key tokens.}}%
\label{fig:supp-alllayer}
\end{figure*}
\revn{We probe the pretrained Nemotron-3-Nano-Omni-30B-A3B~\cite{nemotron3nanoomni2026}, a hybrid Mamba--attention omni model, at 2\,FPS without training.}
\revn{Its input order is system (S), video, audio and question (Q), so audio lies right before the question.}
\revn{We compare three signals at adjacent layers for a fair comparison. LLM attention takes the softmax weights of attention layer 26.}
Mamba layer 25 just before it gives an implicit attention from token $i$ to token $t$, $|C_t^{\top}B_i|\,\exp\!\big(A\sum_{k=i+1}^{t}\Delta_k\big)\,\Delta_i$, which we call decayed. The same term without the exponential decay, $|C_t^{\top}B_i|\,\Delta_i$, is called decay-free.
\revn{In each head, every query row of a map is normalized to sum to one. The map is then averaged over the heads.} For display, it is pooled into bins of each part (S 12, video 80, audio 40 and Q 20 bins), where a cell is the mean weight per key token.

We use 12 clips. Six come from AVE~\cite{tian2018ave}, three from UnAV-100~\cite{geng2023unav} and three from the AV-SyncBench~\cite{zhou2026avsyncbench} timbre split.
The questions ask when an event is both seen and heard (AVE), whether a sound is synchronized (AV-SyncBench), or a four-choice question (UnAV-100).
For the question rows, we compute the share of video in the weight on audio and video tokens and average it over the clips.

\paragraph{Where the question reads.}
\label{sec:suppl-question-mass}
\revn{The question gives 16.9\% of this weight to video under LLM attention. The share is 6.5\% under decayed and 48.8\% under decay-free implicit attention.}
\Cref{fig:suppl-question-mass} shows where this weight falls inside each modality.
\revn{We split the video tokens and the audio tokens each into ten parts of equal length in time order (tenths). Apart from the first tenth, the decayed weight rises toward the question. Its share grows from 0.4\% in the second video tenth to 2.0\% in the last, and from 4.1\% to 31.9\% for audio. The decay-free weight does not rise. It is 9.7\% in the first video tenth and 4.2\% in the last.}

\begin{table}[t]
\centering\tabfont
\caption{Selection-score ablation on TCA-Bench, as plotted in \Cref{fig:tca-selection} of the main paper.}%
\label{tab:supp-tca}
\begin{tabular*}{\linewidth}{@{\extracolsep{\fill}}lcccc@{}}
\toprule
Signal & Visual & Audio & AV binding & Temporal F1\\
\midrule
Full tokens & 5.92 & 4.52 & 0.511 & 0.601\\
\midrule
Uniform & 5.70 & 2.68 & 0.193 & 0.427\\
LLM attention & 5.63 & 2.56 & 0.165 & 0.405\\
\multicolumn{5}{@{}l}{Implicit attention}\\
\quad Decayed & 5.69 & 2.67 & 0.192 & 0.453\\
\quad Decay-free & \textbf{5.88} & \textbf{2.77} & \textbf{0.219} & \textbf{0.479}\\
\bottomrule
\end{tabular*}
\end{table}
\subsection{Distant-evidence QA}
\label{sec:supp-fig2d}
\revn{ChronusAV~\cite{chronusomni2025} splits each video into events and gives every event two captions, one for what is seen and one for what is heard. We turn these annotations into new four-choice questions for \Cref{fig:motivation}(d) of the main paper. Each question tests whether the model can link the two captions of one early event. It quotes one caption of the first event in the first 300\,s, for example its audio caption, and asks which video caption describes the same event. The correct option is the other caption of that event. The three wrong options are captions of the same modality from the next three events of the video. They describe real content at other times, so the model must locate the event. About half of the questions go from audio to video. We use 1,765 test videos that have at least four different event captions.}
\revn{Unlike in \Cref{sec:supp-motivation-setup}, Nemotron-3-Nano-Omni reads each video at 1\,FPS up to 300\,s. Each of the three maps of \Cref{sec:supp-motivation-setup} keeps its top 25\% of the video tokens and of the audio tokens, together with all text tokens. The model then chooses the option with the highest log-probability.}
\revn{The distance is the time from the end of the queried event to the end of the input, where the question starts. \Cref{tab:supp-fig2d} lists the accuracy in each distance bin.}
\revn{Decay-free scores are the most accurate overall at 67.76\% and beat decayed scores in every bin by at least 10.9\%p. At 180 to 240\,s, decay-free scores beat LLM attention by 4.7\%p and decayed ones by 10.9\%p.}

\subsection{Token selection on TCA-Bench}
\label{sec:supp-tca}
\revn{\Cref{tab:supp-tca} lists all scores of \Cref{fig:tca-selection} of the main paper on TCA-Bench~\cite{tcabench2026} clips with Nemotron-3-Nano-Omni. Each signal keeps its top 25\% of tokens, ranked with the captioning prompt of TCA-Bench as the question. All text tokens are kept, and Uniform keeps evenly spaced tokens. GPT-4.1 judges the captions. Visual and audio scores are out of 10, and AV binding is the accuracy of audio--visual binding.}
\revn{Decay-free implicit attention scores best on all four metrics among the compressed inputs. LLM attention scores below Uniform on all four. The largest relative gain of decay-free scores is in AV binding, which needs the audio and the video of the same event. These results support decay-free implicit attention as the importance score of \method.}

\begin{figure*}[t]
  \centering
  \includegraphics[width=\textwidth]{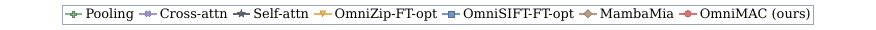}\par
  \captionsetup[subfigure]{justification=centering,singlelinecheck=false,skip=2pt}
  \begin{subfigure}[t]{0.294\textwidth}\centering
    \includegraphics[width=\linewidth]{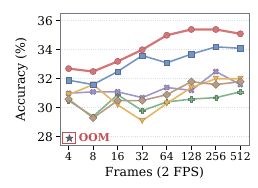}
    \captionsetup{margin={0.20\linewidth,0pt}}\caption{Accuracy}
  \end{subfigure}\hfill
  \begin{subfigure}[t]{0.350\textwidth}\centering
    \includegraphics[width=\linewidth]{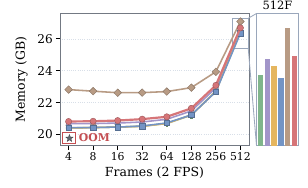}
    \caption{Memory}
  \end{subfigure}\hfill
  \begin{subfigure}[t]{0.350\textwidth}\centering
    \includegraphics[width=\linewidth]{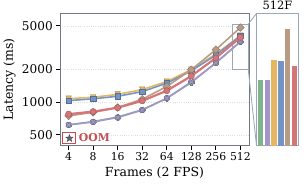}
    \caption{Latency}
  \end{subfigure}
  \caption{\revn{Scaling input frames on OmniVideoBench (7B, 5\% retention, full audio track).}}%
\label{fig:suppl-ovb-tiled}
\end{figure*}

\begin{figure*}[t]
  \centering
  \includegraphics[width=\textwidth]{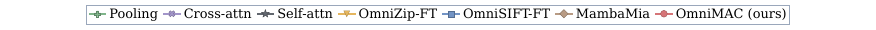}\par
  \captionsetup[subfigure]{justification=centering,singlelinecheck=false,skip=2pt}
  \begin{subfigure}[t]{0.294\textwidth}\centering
    \includegraphics[width=\linewidth]{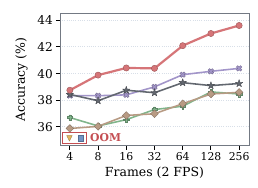}
    \captionsetup{margin={0.20\linewidth,0pt}}\caption{Accuracy}
  \end{subfigure}\hfill
  \begin{subfigure}[t]{0.350\textwidth}\centering
    \includegraphics[width=\linewidth]{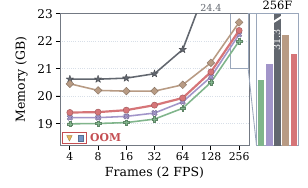}
    \caption{Memory}
  \end{subfigure}\hfill
  \begin{subfigure}[t]{0.350\textwidth}\centering
    \includegraphics[width=\linewidth]{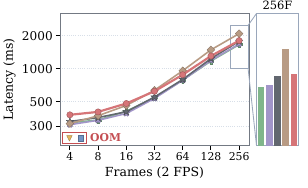}
    \caption{Latency}
  \end{subfigure}
  \caption{\revn{Scaling input frames on WorldSense (7B, 5\% retention, full audio track).}}%
\label{fig:suppl-ws-scaling}
\end{figure*}
\subsection{All attention depths}
\label{sec:supp-alllayer}
\revn{The language model has 52 layers: 23 Mamba, six attention and 23 mixture-of-experts layers. The mixture-of-experts layers act on each token separately and do not mix tokens, so they give no map.}
\revn{\Cref{fig:supp-alllayer} compares each attention layer (5, 12, 19, 26, 33 and 42, counted from zero) with the Mamba layer immediately before it.}
\revn{Each column shows LLM attention (top), decayed (middle) and decay-free (bottom) implicit attention in one color scale. S and Q mark the system and question tokens, and close-up views show the question rows.} \revn{We repeat \Cref{fig:motivation} of the main paper at all six attention layers. Every layer shows the same pattern. The decayed map fades away from the question, and the decay-free map still reaches distant video tokens.}

\subsection{Evidence-distance labels on OmniVideoBench}
\label{sec:supp-av-distance}
\revn{We reuse the reasoning annotations of OmniVideoBench~\cite{omnivideobench2025} to group its questions by how far apart the audio and visual evidence lie (\Cref{tab:av-distance} of the main paper). Each reasoning step names its modality, and many quote a time, such as ``At 1:39, \ldots''. We define the audio--visual evidence distance $d_{AV}$ as the largest gap from an evidence step to the nearest step of the other modality.}

\revn{The 1,000 questions have 3,576 evidence steps. We correct 110 of them in 82 questions, whose time or modality is missing or wrong. A time written in a form that our parser missed is read again, and a step without a time takes the time of the previous step. Some steps carry the wrong modality, such as a step marked as visual that quotes speech (``At 2:12, the woman said `My turn'.''). We relabel these 15 steps by their content. A wrong audio time is replaced with the time of the quoted speech in a Whisper~\cite{radford2023robust} transcript. After these fixes, 691 questions have a time for both modalities, and the four bins of $d_{AV}$ hold 101, 239, 181 and 170 of them.}
\revn{We regroup the per-question results of the 7B models at 5\% retention by $d_{AV}$, so no model is run again. \method\ is the most accurate compression method in every bin (tied at more than 45\,s), whether the audio and visual evidence lie together or far apart. The largest margin, 3.8\%p over OmniSIFT-FT, is at 1 to 10\,s, and the margin over it remains 0.6\%p beyond 45\,s.}

\begin{table}[t]
\centering
\tabfont\setlength{\tabcolsep}{3pt}
\definecolor{apackfull}{HTML}{EFEAE7}\definecolor{apackours}{HTML}{E9F2FF}
\caption{\revn{Video-MME accuracy (\%) of the 7B models at 5\% retention, with audio and without subtitles.}}
\label{tab:supp-vmme-shortvid}
\begin{tabularx}{\linewidth}{@{}Xc@{}}
\toprule
Method & Accuracy\\
\midrule
\multicolumn{1}{@{}>{\columncolor{apackfull}[0pt][\tabcolsep]}l}{Full tokens} & \multicolumn{1}{>{\columncolor{apackfull}[\tabcolsep][0pt]}c@{}}{66.22}\\ %
\multicolumn{2}{@{}l}{\tabgroup{Training-free compression}}\\
Random & 56.70\\
OmniZip~\cite{omnizip2025} & 55.33\\
OmniSelect~\cite{omniselect2026} & 51.44\\
OmniPack~\cite{omnipack2026} & OOM\\
\multicolumn{2}{@{}l}{\tabgroup{Jointly trained compression}}\\
Pooling & 53.26\\
Cross-attn & 54.07\\
OmniZip-FT~\cite{omnizip2025} & \underline{60.96}\\
OmniSIFT-FT~\cite{omnisift2026} & 60.78\\
MambaMia~\cite{mambamia2025} & 56.11\\
\multicolumn{1}{@{}>{\columncolor{apackours}[0pt][\tabcolsep]}l}{\method} & \multicolumn{1}{>{\columncolor{apackours}[\tabcolsep][0pt]}c@{}}{\textbf{62.04}}\\
\bottomrule
\end{tabularx}
\par\vspace{1pt}{\tabnote\raggedright Bold/underline: best/second-best compression method. OOM: out of memory.\par}
\end{table}
\begin{table}[t]
\centering
\tabfont\setlength{\tabcolsep}{3.2pt}
\definecolor{apackfull}{HTML}{EFEAE7}\definecolor{apackours}{HTML}{E9F2FF}
\caption{\revn{FutureOmni accuracy (\%) of the 3B models at 5\% retention by audio type and forecasting pattern.}}
\label{tab:supp-futureomni}
\begin{tabularx}{\linewidth}{@{}X*{7}{c}@{}}%
\toprule
 & \multicolumn{3}{c}{Audio type} & \multicolumn{3}{c}{Pattern} & \\
\cmidrule(l){2-4}\cmidrule(l){5-7}
Method & Mus. & Snd. & Sp. & Cau. & Rou. & The. & All\\
\midrule
\rowcolor{apackfull}\multicolumn{1}{@{}>{\columncolor{apackfull}[0pt][\tabcolsep]}l}{Full tokens} & 55.7 & 51.7 & 42.1 & 49.6 & 64.2 & 26.9 & \multicolumn{1}{>{\columncolor{apackfull}[\tabcolsep][0pt]}c@{}}{49.03}\\
\multicolumn{8}{@{}l}{\tabgroup{Training-free compression}}\\
Random & 54.5 & 50.3 & \underline{45.9} & \underline{50.4} & 64.2 & \underline{28.6} & \underline{49.81}\\
OmniZip~\cite{omnizip2025} & 56.0 & 51.4 & 42.6 & 48.8 & 65.8 & \underline{28.6} & 49.23\\
OmniSelect~\cite{omniselect2026} & \underline{56.9} & 49.3 & 44.2 & 48.9 & \underline{67.5} & 28.0 & 49.61\\
OmniPack~\cite{omnipack2026} & \underline{56.9} & \underline{51.7} & 42.8 & 50.1 & 65.4 & 27.5 & 49.71\\
\multicolumn{8}{@{}l}{\tabgroup{Jointly trained compression}}\\
\rowcolor{apackours}\multicolumn{1}{@{}>{\columncolor{apackours}[0pt][\tabcolsep]}l}{\method} & \textbf{60.6} & \textbf{56.6} & \textbf{50.4} & \textbf{54.8} & \textbf{69.5} & \textbf{37.9} & \multicolumn{1}{>{\columncolor{apackours}[\tabcolsep][0pt]}c@{}}{\textbf{55.32}}\\
\bottomrule
\end{tabularx}
\par\vspace{1pt}{\tabnote\raggedright\noindent Mus./Snd./Sp.: music, sound and speech audio. Cau./Rou./The.: causal, routine-sequence and thematic-montage forecasting.\par}%
\end{table}
\begin{table}[t]
\caption{Efficiency on WorldSense (Qwen2.5-Omni-7B).}%
\label{tab:supp-efficiency-ws}
\centering
\definecolor{ours}{RGB}{232,242,250}
\definecolor{apacktablegroup}{HTML}{F1F3F5}
\tabfont
\begin{tabularx}{\linewidth}{@{}X*{5}{r}@{}}
\toprule
\multirow{3}{*}{Method} & \multicolumn{2}{c}{Quality} & \multicolumn{3}{c}{Efficiency} \\
\cmidrule(lr){2-3}\cmidrule(l){4-6}
 & Acc. & $R$ & TFLOPs & Latency$^{\dagger}$ & Memory \\
 & (\%) & (\%) & & (ms) & (GB) \\
\midrule
Full tokens & 49.87 & 100 & 210.23 & 2980 & 26.05 \\
\rowcolor{apacktablegroup}\multicolumn{6}{@{}l}{\tabgroup{Fine-tuned LLM + training-free compression}} \\
Random & 38.18 & 5 & 8.65 & 1148 & 20.46 \\
OmniZip~\cite{omnizip2025} & 37.48 & 5 & 9.21 & 1224 & 25.02 \\
OmniSelect~\cite{omniselect2026} & 36.00 & 5 & 8.34 & 1207 & 22.09 \\
OmniPack~\cite{omnipack2026} & \underline{41.02} & 5 & 8.65 & 1253 & 23.42 \\
\rowcolor{apacktablegroup}\multicolumn{6}{@{}l}{\tabgroup{Fine-tuned LLM + jointly trained compression}} \\
Pooling & 38.30 & 5 & 8.97 & 1297 & 20.46 \\
Cross-attn & 40.32 & 5 & 8.97 & 1420 & 20.70 \\
Self-attn & 39.41 & 5 & 8.64 & 1257 & 23.52 \\
OmniZip-FT~\cite{omnizip2025} & 39.31 & 5 & 9.63 & 1229 & 23.89 \\
OmniSIFT-FT~\cite{omnisift2026} & 40.83 & 5 & 8.83 & 1232 & 25.03 \\
MambaMia~\cite{mambamia2025} & 38.75 & 5 & 8.08 & 1645 & 21.10 \\
\multicolumn{1}{@{}>{\columncolor{ours}[0pt][\tabcolsep]}l}{\method} & \multicolumn{1}{>{\columncolor{ours}}r}{\textbf{43.16}} & \multicolumn{1}{>{\columncolor{ours}}r}{5} & \multicolumn{1}{>{\columncolor{ours}}r}{8.65} & \multicolumn{1}{>{\columncolor{ours}}r}{1300} & \multicolumn{1}{>{\columncolor{ours}[\tabcolsep][0pt]}r@{}}{20.84} \\
\bottomrule
\end{tabularx}
\par\vspace{3pt}\raggedright\tabnote
$^{\dagger}$From earlier timing runs, not comparable across methods.%

\end{table}
\begin{figure}[t]
  \centering
  \includegraphics[width=\columnwidth]{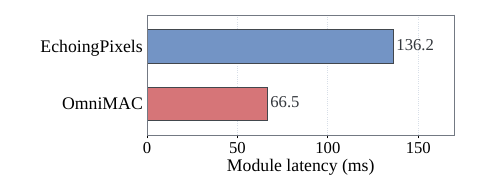}
  \caption{\revn{Compression module latency on Qwen2.5-Omni-3B (DailyOmni) at 5\% and 10\% retention.}}%
\label{fig:suppl-echo}
\end{figure}
\section{Additional Main Results}
\label{sec:supp-main}

\subsection{Video-MME with the 7B models}
\label{sec:supp-main-7b-vmme}
\revn{\Cref{tab:supp-vmme-shortvid} adds Video-MME to the 7B comparison of \Cref{tab:main-7b} of the main paper, with at most 768 frames as for the 3B model in \Cref{tab:main-3b}. \method\ is the most accurate compression method, at 62.04\%. OmniZip, OmniSelect, Pooling, Cross-attn and MambaMia score below Random, which reaches 56.70\%. Video-MME includes videos of up to one hour, and keeping 5\% of such long inputs leaves few tokens for each minute. A budget spread poorly over the video can then do worse than uniform sampling. Jointly training the selection reduces this problem. OmniZip-FT is 5.6\%p more accurate than the training-free OmniZip, and OmniSIFT-FT is 4.1\%p more accurate than Random. These gains support training the compression module together with the language model, which our joint stage also does.}%

\subsection{FutureOmni with the 3B models}
\label{sec:supp-main-3b-futureomni}
\revn{\Cref{tab:supp-futureomni} evaluates the 3B models of \Cref{tab:main-3b} of the main paper on FutureOmni, with the same input setting as the other benchmarks (2\,FPS, at most 128 frames, 5\% retention). \method\ reaches 55.3\%, 5.5\%p above the next method. It is also the most accurate for every audio type and forecasting pattern, by 2.0 to 9.3\%p over the next method. The largest gain is on thematic montages. All compression methods score above full tokens on this benchmark.}

\section{Additional Efficiency Results}
\label{sec:supp-efficiency}

\subsection{Long-video scaling}
\label{sec:suppl-ovb-tiled}\label{sec:suppl-ws-scaling}
\begin{table}[t]
\centering\tabfont\setlength{\tabcolsep}{4pt}
\caption{\revn{Compression module latency (ms) by video length on Qwen2.5-Omni-3B at 20\% retention.}}%
\label{tab:supp-echo}
{\setlength{\tabcolsep}{2pt}\begin{tabularx}{\linewidth}{@{}X*{7}{r}@{}}
\toprule
 & \multicolumn{4}{c}{EchoingPixels} & \multicolumn{3}{c@{}}{Ours}\\
\cmidrule(l){2-5}\cmidrule(l){6-8}
Length & Module & Decoder & Total & EP & \method & Decoder & Scaled\\
\midrule
5\,s & 8.2 & 19.6 & 27.8 & 10.5 & 27.7 & 36.6 & 14.8\\
10\,s & 16.3 & 30.1 & 46.4 & 19.1 & 32.1 & 42.6 & 22.7\\
20\,s & 38.9 & 47.3 & 86.2 & 40.9 & 43.3 & 64.1 & 32.0\\
30\,s & 71.3 & 66.1 & 137.4 & 67.9 & 53.9 & 92.2 & 38.6\\
60\,s & 223.8 & 124.8 & 348.6 & 190.5 & 89.0 & 163.0 & 68.1\\
\bottomrule
\end{tabularx}}
\par\vspace{1pt}{\tabnote\raggedright Scaled: ours\,$\times$\,reported decoder\,/\,our decoder.\par}
\end{table}
\begin{table*}[t]
\centering\tabfont\setlength{\tabcolsep}{4pt}\definecolor{apackours}{HTML}{E9F2FF}
\caption{\revn{Latency breakdown (ms) on OmniVideoBench with the full audio track (Qwen2.5-Omni-7B, 5\% retention).}}
\label{tab:supp-latency-breakdown}
\begin{tabularx}{\textwidth}{@{}lr*{9}{>{\raggedleft\arraybackslash}X}@{}}
\toprule
 & & \multicolumn{3}{c}{Encoding and compression} & \multicolumn{3}{c}{Decoder prefill} & \multicolumn{3}{c@{}}{Total}\\
\cmidrule(l){3-5}\cmidrule(l){6-8}\cmidrule(l){9-11}
Method & Params & 4F & 128F & 512F & 4F & 128F & 512F & 4F & 128F & 512F\\
\midrule
Cross-attn & 102.8M & 522 & 1384 & 3327 & 95 & 148 & 270 & 618 & 1533 & 3598\\
MambaMia & 297.9M & 659 & 1847 & 4589 & 89 & 135 & 240 & 749 & 1983 & 4830\\
OmniZip-FT-opt & 0 & 962 & 1818 & 3785 & 113 & 167 & 293 & 1076 & 1986 & 4079\\
OmniSIFT-FT-opt & 4.9M & 938 & 1786 & 3761 & 94 & 150 & 283 & 1033 & 1937 & 4045\\
\rowcolor{apackours}\multicolumn{1}{@{}>{\columncolor{apackours}[0pt][\tabcolsep]}l}{\method} & 184.4M & 681 & 1590 & 3663 & 94 & 145 & 260 & 776 & 1736 & \multicolumn{1}{>{\columncolor{apackours}[\tabcolsep][0pt]}r@{}}{3924}\\
\bottomrule
\end{tabularx}
\par\vspace{1pt}{\tabnote\raggedright Params: parameters of the compression module. Encoding and compression: audio and visual encoders with the compression module, before the decoder. F: input frames.}
\end{table*}
\begin{table}[t]
\centering\tabfont\setlength{\tabcolsep}{4pt}
\definecolor{apackours}{HTML}{E9F2FF}
\caption{\revn{Sensitivity of the 7B model on OmniVideoBench. The default setting (shaded) gives the highest accuracy for $\tau$ and $\lambda_R$ and is within 0.4\%p of the best segment length.}}%
\label{tab:supp-sensitivity}
\begin{tabularx}{\linewidth}{@{}X*{5}{c}@{}}
\toprule
Segment length (s) & \cellcolor{apackours}2 & 4 & 6 & 8 & 10\\
Accuracy (\%) & \cellcolor{apackours}\underline{35.70} & 34.80 & 34.50 & \textbf{36.10} & 35.00\\
\midrule
Merging temperature $\tau$ & 0.1 & 0.3 & \cellcolor{apackours}0.5 & 0.7 & 0.9\\
Accuracy (\%) & 32.30 & 34.40 & \cellcolor{apackours}\textbf{35.70} & 34.80 & \underline{35.60}\\
\midrule
Alignment weight $\lambda_R$ & 0 & \cellcolor{apackours}0.1 & 0.2 & 0.3 & 0.4\\
Accuracy (\%) & 35.40 & \cellcolor{apackours}\textbf{35.70} & \underline{35.50} & \underline{35.50} & \underline{35.50}\\
\bottomrule
\end{tabularx}
\par\vspace{2pt}{\tabnote\raggedright Shaded: default (one shared run). Bold/underline: best/second best in each row.\par}
\end{table}

\begin{table*}[t]
\centering
\tabfont\setlength{\tabcolsep}{2pt}
\definecolor{ours}{RGB}{232,242,250}
\definecolor{apacktablegroup}{HTML}{F1F3F5}
\caption{\revn{Taxonomy of recent token compression methods.}}%
\label{tab:supp-taxonomy}
\begin{tabular*}{\textwidth}{@{\extracolsep{\fill}}lccccclll@{}}
\toprule
Method & A & V & Stage & Trained & Query & Selection signal & Audio--visual budget & Temporal budget\\
\midrule
\rowcolor{apacktablegroup}\multicolumn{9}{@{}l}{\tabgroup{Training-free omni-modal compression}}\\
OmniZip~\cite{omnizip2025} & \checkmark & \checkmark & Pre & $\times$ & $\times$ & Audio attention, similarity & Fixed per-modality ratios & Per time window\\
DASH~\cite{dash2026} & \checkmark & \checkmark & Pre & $\times$ & $\times$ & Boundary, uniqueness, attention & Fixed per-modality ratios & Per audio-driven segment\\
OmniSelect~\cite{omniselect2026} & \checkmark & \checkmark & Pre & $\times$ & \checkmark & Query relevance, attention & Fixed per-modality ratios & Per temporal group\\
OmniFocus~\cite{omnifocus2026} & \checkmark & \checkmark & Pre & $\times$ & \checkmark & Query, cross-modal similarity & Fixed per-modality ratios & Per 2-s chunk\\
Omni-Prune~\cite{omniprune2026} & \checkmark & \checkmark & Pre & $\times$ & \checkmark & Attention, query relevance & Joint top-$K$ & Per audio-peak window\\
OmniPack~\cite{omnipack2026} & \checkmark & \checkmark & Pre+Inner & $\times$ & \checkmark & Attention, text relevance & Fixed per-modality ratios & Global\\
OmniDrop~\cite{omnidrop2026} & \checkmark & \checkmark & Pre+Inner & $\times$ & \checkmark & Query attention, diversity & Fixed ratios, then joint top-$K$ & Global\\
A-PACK~\cite{apack2026} & \checkmark$^{\dagger}$ & \checkmark & Pre+Inner & $\times$ & \checkmark & Local alignment, query attention & Audio kept, then joint top-$K$ & Per scene segment\\
\rowcolor{apacktablegroup}\multicolumn{9}{@{}l}{\tabgroup{Trained omni-modal compression}}\\
OmniSIFT~\cite{omnisift2026} & \checkmark & \checkmark & Pre & \checkmark & $\times$ & Feature distance, learned score & Fixed per-modality ratios & Uniform per 2-s chunk\\
EchoingPixels~\cite{echoingpixels2025} & \checkmark & \checkmark & Pre & \checkmark & \checkmark & Learned joint saliency & Joint top-$K$ & Global\\
AVOC~\cite{avoc2026} & \checkmark & \checkmark & Pre & \checkmark & \checkmark & Learned relevance, diversity & Fixed per-modality ratios & Global\\
ContextGuard~\cite{contextguard2026} & $\times$ & \checkmark & Pre & \checkmark & $\times$ & Audio-to-video predictability & Fixed video ratio & Temporal merging\\
\rowcolor{apacktablegroup}\multicolumn{9}{@{}l}{\tabgroup{State-space compression}}\\
BIMBA~\cite{islam2025bimba} & $\times$ & \checkmark & Pre & \checkmark & $\times^{\ddagger}$ & Selective-scan queries & Fixed video ratio & Fixed spatiotemporal grid\\
MambaMia~\cite{mambamia2025} & $\times$ & \checkmark & Pre & \checkmark & $\times$ & Bidirectional scan, pooling & Fixed video ratio & Learned frame selection\\
\rowcolor{ours}\method\ (ours) & \checkmark & \checkmark & Pre & \checkmark & \checkmark & Decay-free scan relevance & Dynamic by query and A/V & Per 2-s segment\\
\bottomrule
\end{tabular*}
\par\vspace{1pt}{\tabnote\raggedright A/V: audio/video pruned. Pre/Inner: before/inside the LLM. Global: one selection over the whole sequence. $\dagger$Audio pruned only inside the LLM. $\ddagger$Optional question-conditioned variant.\par}
\end{table*}

\paragraph{Optimized audio attention on OmniVideoBench.}
The official code of OmniZip-FT and OmniSIFT-FT builds the full attention map of the audio encoder, so both run out of memory from 4 frames in \Cref{fig:long-video} of the main paper.
\revn{\Cref{fig:suppl-ovb-tiled} repeats that figure with an optimized version \mbox{(-opt)} that computes the same map in smaller blocks. Both methods then run at every frame count.}
\revn{\method\ stays the most accurate at every frame count. At 512 frames, it reaches 35.1\% against 34.1\% for OmniSIFT-FT-opt and 32.0\% for OmniZip-FT-opt. It is also 3.0\% and 3.8\% faster than these two methods, while their memory is at most 0.33\,GB (1.2\%) lower.}
\revn{Against MambaMia, ours is 19\% faster and uses 0.40\,GB less memory at 512 frames.}
\revn{The cost over Cross-attn shrinks as frames grow. Ours is 26\% slower at 4 frames but only 9\% slower at 512 frames, where its memory is within 0.06\,GB of Cross-attn.}%

\subsection{Efficiency on WorldSense}
\label{sec:suppl-ws-efficiency}
\revn{WorldSense videos last 141.1\,s on average, against 385.5\,s for OmniVideoBench. \Cref{fig:suppl-ws-scaling} scales the frames with the full audio track, and \Cref{tab:supp-efficiency-ws} repeats \Cref{tab:efficiency} of the main paper with at most 128 frames and the first 300\,s of audio.}
\revn{\method\ is the most accurate at every frame count and reaches 43.6\% at 256 frames.  At 256 frames, it is 8.7\% slower than Pooling and 7.3\% slower than Cross-attn, and it uses only 0.38 and 0.14\,GB more memory. It is 13.6\% faster than MambaMia and uses 0.30\,GB less memory.} %
\revn{In \Cref{tab:supp-efficiency-ws}, OmniZip-FT and OmniSIFT-FT use 3.05 and 4.19\,GB more memory than ours, because they build the full audio attention map. With the full audio track, both run out of memory from 4 frames.}

\paragraph{\method\ against Self-attn.}
\revn{Self-attn runs out of memory from 4 frames on OmniVideoBench (\Cref{fig:long-video} of the main paper) but not on WorldSense, whose audio is shorter (124 against 213\,s on average). Its module has 1.8 times fewer parameters (102.8M against 184.4M), yet its latency nearly matches ours at 256 frames (1,787 against 1,811\,ms). Our extra parameters add a fixed cost per token, while the full attention map of Self-attn over the $N{+}K$ tokens of each modality grows with the square of the number of tokens. Ours is thus 15\% slower at 4 frames but only 1.3\% slower at 256 frames, where it uses 8.9\,GB less memory.}

\paragraph{Audio length and memory.}
OmniZip-FT and OmniSIFT-FT use more memory on OmniVideoBench (30.70 and 32.52\,GB in \Cref{tab:efficiency} of the main paper) than on WorldSense (23.89 and 25.03\,GB), although both benchmarks keep at most 300\,s of audio.
\revn{OmniVideoBench questions reach this limit more often.}
\revn{The official code of both methods builds the full attention map of the audio encoder, so the memory added during a question grows with the square of the audio length.}
For OmniZip-FT on OmniVideoBench, this growth is 0.83\,GB for questions with less than 100\,s of audio and 18.40\,GB at the 300-s limit.
\revn{Video tokens are similar on average (8,440 and 8,406), so video does not explain it.}

\subsection{Comparison with EchoingPixels}
\label{sec:suppl-echo}
\revn{EchoingPixels~\cite{echoingpixels2025} selects tokens with attention over the whole audio--visual stream. Its trained weights are not public, so we compare the latency of its compression module in two ways. We use the values reported in its paper, and we also run its official module code on our RTX A6000 without the trained weights. The weight values do not change the latency. As in its paper, we measure on DailyOmni, using 864 questions whose videos last 30 to 60\,s. Our module takes 66.5\,ms, against 136.2\,ms reported for EchoingPixels (\Cref{fig:suppl-echo}). The official EchoingPixels code takes 105.4\,ms on the same questions with the same numbers of tokens, so our run shows the same ordering as the reported value. Both modules first process every audio--visual token and keep the top-scoring tokens only at the end. Retention changes only how many tokens this last step keeps, so the latency stays the same from 5\% to 10\%. Ours takes 66.52 and 66.48\,ms, and EchoingPixels reports 136.2\,ms for both. \Cref{tab:supp-echo} compares the latency by video length at 20\% retention, with each DailyOmni video cut to its first 5, 10, 20, 30 and 60\,s. Our run of EchoingPixels (EP) uses the token counts of these clips and follows the reported values closely. Ours is 1.3$\times$ faster than EP at 30\,s and 2.1$\times$ faster at 60\,s, while its fixed cost of about 25\,ms makes it slower than EP up to 20\,s, by up to 17\,ms. Scaled gives 3.3$\times$ at 60\,s, as in \Cref{fig:echo-latency} of the main paper.}

\subsection{Latency breakdown}
\label{sec:suppl-latency-breakdown}
\revn{\Cref{tab:supp-latency-breakdown} splits the latencies of \Cref{fig:suppl-ovb-tiled} into encoding with compression, which runs before the decoder, and the decoder prefill. Every method keeps about 5\% of the tokens, so the decoder prefill is similar across methods, and the differences come from the first part. Cross-attn compresses each 2-s chunk with one fused attention call, so its first part is close to the encoder time alone. Over Cross-attn, the module of \method\ adds 20\%, 12\% and 9\% of its latency at 4, 128 and 512 frames, so the module cost shrinks as the input grows. OmniSIFT-FT-opt has 38 times fewer module parameters, but its extra time is 40\%, 21\% and 11\% of its latency because it scores the full audio attention map. Ours is therefore 25\%, 10\% and 3\% faster than OmniSIFT-FT-opt. Against MambaMia, which scans each modality separately, ours is 4\% slower at 4 frames but 12\% and 19\% faster at 128 and 512 frames.} %

\section{Sensitivity}
\label{sec:supp-sensitivity}

\revn{We vary one inference setting of the 7B model at a time on all 1,000 OmniVideoBench questions with $R=4.5\%$, without retraining, and \Cref{tab:supp-sensitivity} lists the accuracy. All three sweeps share one default run (2\,s, $\tau=0.5$ and $\lambda_R=0.1$). The segment is the unit of the scan order, the budget and merging (\Cref{alg:omnimac}). Training uses 2-s segments only, yet segments of 4 to 10\,s stay within 1.2\%p of the default. The temperature $\tau$ of \cref{eq:merge} sets how sharply the merging weights favor tokens similar to the anchor. Values from 0.3 to 0.9 stay within 1.3\%p of the default. At $\tau=0.1$, the weights concentrate on the few tokens most similar to the anchor, and accuracy drops by 3.4\%p. The weight $\lambda_R$ of \cref{eq:avsplit} sets how much the audio--video alignment $R_s$ lowers the audio share of a segment. Values from 0 to 0.4 stay within 0.3\%p of the default and keep at least 97\% of its predictions. Our module thus needs little tuning of these settings, as long as $\tau$ is not very low.}

\section{Qualitative Examples}
\label{sec:supp-qualitative}
\begin{figure*}[p]
  \centering
  \includegraphics[width=\textwidth]{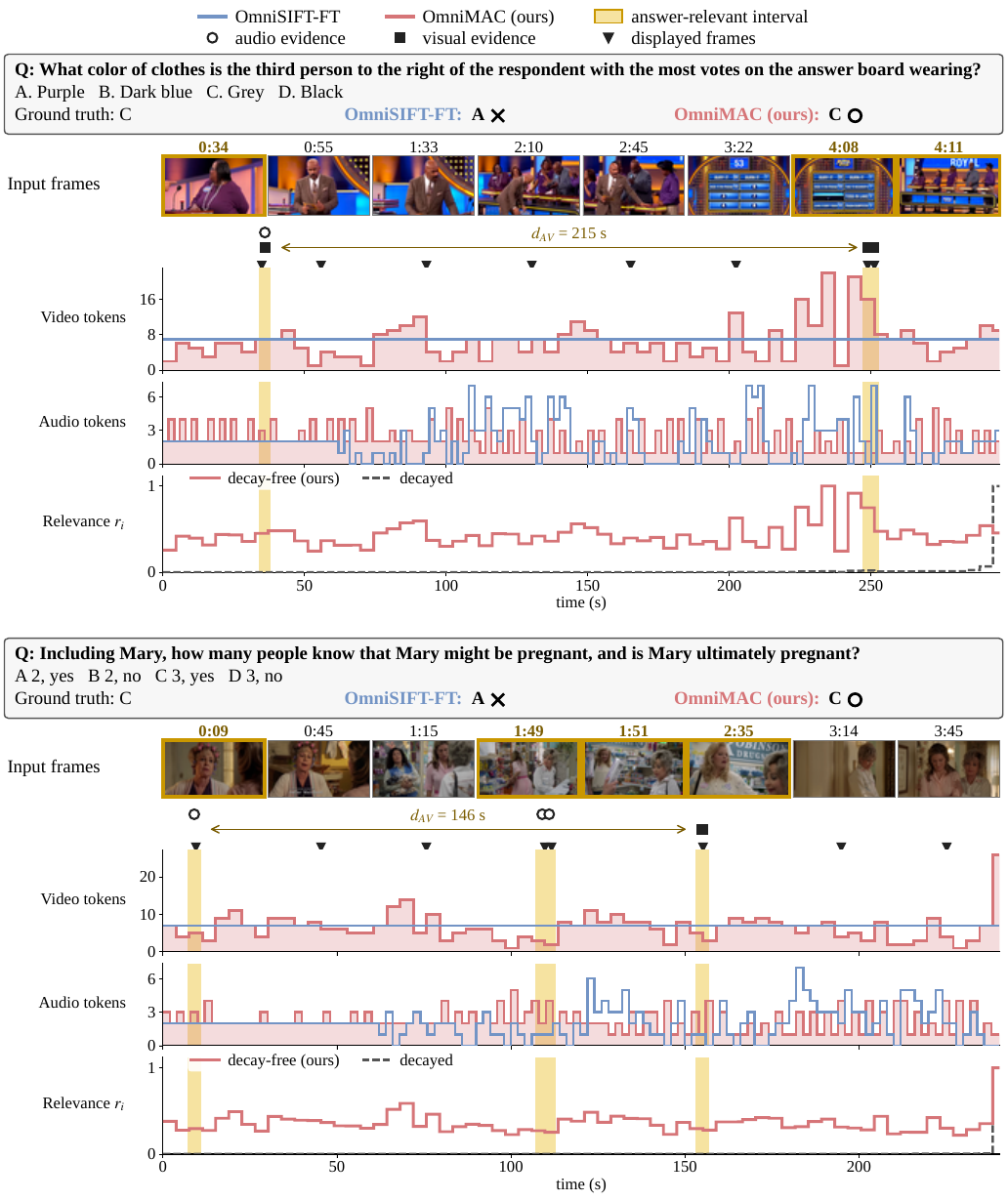}
  \caption{\revn{Tokens kept by OmniSIFT-FT and \method\ on two OmniVideoBench questions with large $d_{AV}$ (7B, 5\% retention). Gold marks the evidence intervals. The bottom plots give the relevance $r_i$ of \method\ with and without decay, normalized to a maximum of 1.}}
  \label{fig:supp-qualitative-ovb}
\end{figure*}

\begin{figure*}[p]
  \centering
  \includegraphics[width=\textwidth]{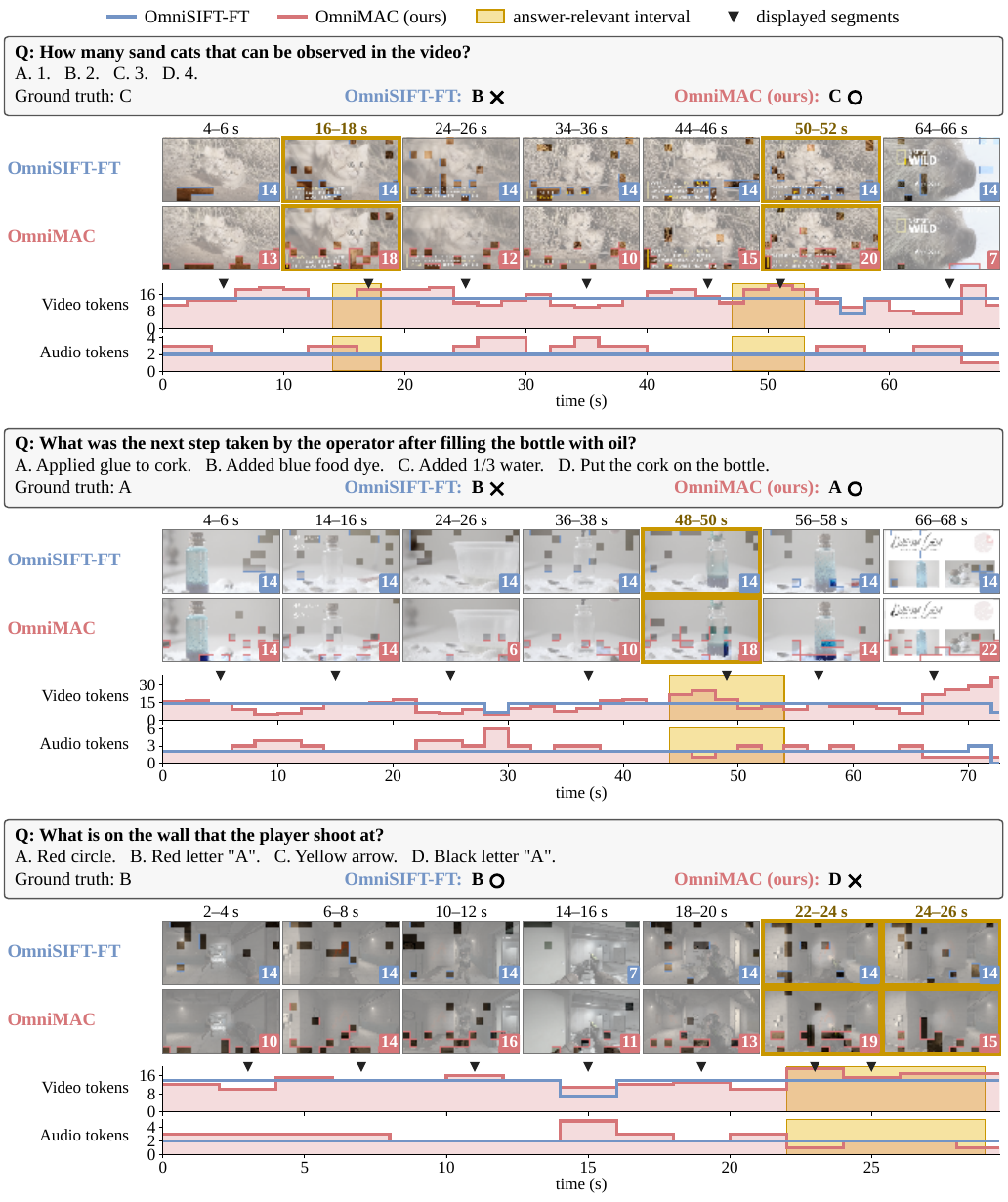}
  \caption{\revn{Tokens kept by OmniSIFT-FT and \method\ on three Video-MME questions (7B, 5\% retention). Frames and plots show the kept tokens of each 2-s segment. Gold marks the evidence intervals that we annotate. The third question is one that \method\ misses.}} %
  \label{fig:supp-qualitative}
\end{figure*}

\revn{\Cref{fig:supp-qualitative-ovb} shows two OmniVideoBench questions with a large audio--visual evidence distance, which \method\ answers correctly and OmniSIFT-FT does not. In the first, the respondent with the most votes speaks at 0:36, and the answer board and the line of contestants appear 215\,s later, at 4:08--4:11. Around the board, ours keeps 16 and 24 video tokens per 4-s window, about three and four times its average, while OmniSIFT-FT keeps 7 and 14. The decay-free relevance also links the two distant pieces of evidence. It is 0.48 of its maximum at the speech and 0.75 at the board, and the first half of the video receives 47\% of the relevance. A decayed score of the same scan stays below 0.02 at both and gives less than 1\% to the first half. With it, ours answers A, which is wrong. In the second, the evidence is speech at 0:09 and 1:49--1:51 and a scene at 2:35, so $d_{AV}$ is 146\,s. At the three speech steps, ours keeps 7, 10 and 8 audio tokens per 4-s window, against its average of 4.5, while OmniSIFT-FT keeps 6, 3 and 4.}
\revn{\Cref{fig:supp-qualitative} also shows the tokens that OmniSIFT-FT and ours keep for three Video-MME short questions on Qwen2.5-Omni-7B at 5\% retention. OmniSIFT-FT keeps a fixed 7 video tokens in every frame row and 2 audio tokens in almost every 2-s segment. Ours varies its budget from 5 to 37 video tokens and from 1 to 6 audio tokens per segment, and it raises the video budget where the answer lies. In the first question, it keeps 18 to 20 video tokens per segment while the third kitten appears, above its average of 14. In the second, its largest budgets inside the evidence, 22 and 25 video tokens, fall at 44--48\,s, when the glue is added. Over the three questions, the evidence intervals receive 20.1\%, 16.8\% and 32.5\% of its video tokens, more than for OmniSIFT-FT and a uniform split.}
\revn{The third question is a failure case. Ours again favors the evidence, with 32.5\% of its video tokens against 27.6\% for OmniSIFT-FT, but answers that the letter on the wall is black rather than red. The answer depends on the color of a small letter. Each anchor aggregates the unselected tokens assigned to it, so such a fine detail can be blurred. We return to this limitation in \Cref{sec:supp-limitations}.}

\section{Taxonomy of Token Compression Methods}
\label{sec:supp-taxonomy}

\Cref{tab:supp-taxonomy} compares \method\ with recent token compression methods.
It is the only state-space method that prunes both modalities and selects tokens by question.
\revn{Most training-free methods keep fixed ratios per modality, and six of them split the budget by local windows or segments. Among the trained methods, only EchoingPixels and AVOC condition the selection on the question. \tlred{OmniSIFT splits its budget uniformly over 2-s chunks, while EchoingPixels and AVOC select once over the whole sequence.} The state-space methods BIMBA and MambaMia compress video only. Ours alone sets the audio--video budget of each 2-s segment dynamically from question relevance.}

\section{Limitations and Future Work}
\label{sec:supp-limitations}
\revn{Anchor merging averages unselected tokens into each anchor. This can blur fine details carried by few tokens, such as the color of small on-screen text. \method\ conditions its scan and token scores on the question. In a multi-turn dialogue, each new question therefore triggers another compression pass. The total retention is fixed, so easy and hard questions keep the same share of tokens. The 7B and 3B models share one training set, and training caps each video at 128 frames. The larger backbone may benefit from more data and longer clips. Segment budgets are normalized over the whole stream, so the current pipeline needs the full video before compression.}
\revn{Future work could keep sharp local tokens out of the merging average. Such a change should add few parameters to keep the module cheap. A question-independent scan could process each video once and cache its states. Light per-question scoring could then reuse those states across turns. Predicting the retention per question could give fewer tokens to easy questions and more to hard ones. Larger training sets with longer clips could further strengthen the 7B model. Longer training clips would also match the long-video evaluation more closely. Finally, causal budget rules would allow online streaming, and the linear-time scan of \method\ also suits on-device use on long streams.}

\clearpage

\end{document}